\pdfoutput=1
\documentclass[11pt]{llncs}
\usepackage[margin=0.9in]{geometry}

\usepackage{makeidx}
\usepackage[dvips]{graphicx}
\usepackage{graphicx}
\usepackage{comment}
\usepackage{threeparttable}

\usepackage{listings}
\usepackage{bm}
\usepackage{array}
\usepackage{url}
\usepackage{calc}
\usepackage{float}
\usepackage{latexsym}
\usepackage{rotating}
\DeclareGraphicsExtensions{.eps,.jpg,.png,.pdf}
\usepackage[usenames, dvipsnames]{xcolor}
\usepackage[sort,nocompress]{cite}
\usepackage{colortbl}
\usepackage{mathtools}
\usepackage{multirow}
\usepackage{lscape}
\usepackage{amsmath}
\usepackage{dsfont}

\usepackage{amsthm,amsfonts,amssymb}
\usepackage[hidelinks]{hyperref}
\usepackage{cleveref}
\usepackage{booktabs}
\usepackage{pdflscape}

\usepackage{enumitem}

\usepackage{tikz}
\usetikzlibrary{arrows,shapes}
\usetikzlibrary{plotmarks}

\newcommand{\N}{\mathbb{N}}

\newcommand{\F}{\mathbb{F}}

\newcommand{\n}{\mathfrak{n}}

\newcommand{\fhe}[1]{\hat{#1}}
\newcommand{\mlwe}{\text{MLWE}}
\newcommand{\lwe}{\text{LWE}}

\newcommand{\gsw}{\text{GSW}}
\newcommand{\ring}{\mathcal{R}}

\newcommand{\BN}{\mathcal{B}_n}
\newcommand{\Bn}[1]{\mathcal{B}_{#1}}

\newcommand{\classf}[3]{\mathcal{F}_{#1,#2,#3}}

\newcommand{\AI}{\mathsf{AI}}
\newcommand{\FAI}{\mathsf{FAI}}
\newcommand{\NL}{\mathsf{NL}}

\newcommand{\WD}[2]{\mathcal{WD}^{#1}_{#2}}

\newcommand{\Ekn}[2]{\mathsf{E}_{#1,#2}}

\newcommand{\wt}[1]{W_{#1}}

\newcommand{\phikn}[2]{\varphi_{#1,#2}}

\newcommand{\supp}{\mathsf{supp}}

\newcommand{\w}{\mathsf{w_H}}
\newcommand{\hd}{\mathsf{d_H}}
\newcommand{\degg}{\mathsf{deg}}

\newcommand{\wtk}[2]{\mathcal{W}_{#1,#2}}

\newcommand{\Dtkna}[4]{\mathsf{D}_{#1,#2,#3}(#4)}

\newcommand{\thr}[2]{\mathsf{T}_{{#1},{#2}}}

\usepackage{algorithm,algpseudocode}

\algnewcommand\algorithmicparfor{\textbf{par-for}}
\algdef{S}[FOR]{ParFor}[1]{\algorithmicparfor\ #1\ \algorithmicdo}

\newcommand{\ie}{\textit{i.e.} }
\newcommand{\eg}{\textit{e.g.} }

\newcommand{\dotoplus}{\mathbin{\dot{\oplus}}}

\begin{document}

\title{
Simplicity: A Filtered LFSR Stream Cipher \\for Hybrid Homomorphic Encryption
}

	\titlerunning{Simplicity: a filtered LFSR for HHE}

	\author{
		\mbox{Antonio Guimarães \orcidID{0000-0001-5110-6639}},
		\mbox{Chunlei Li \orcidID{0000-0002-3792-769X}},
		\mbox{Pierrick M\'eaux\orcidID{0000-0001-5733-4341}}
	}
	\authorrunning{ A. Guimarães}
\authorrunning{C. Li}
	\authorrunning{ P. M\'eaux}
	\institute{IMDEA Software Institute, Madrid, Spain,\\
	\email{antonio.guimaraes@imdea.org}\\
University of Bergen, Bergen, Norway,\\
\email{Chunlei.Li@uib.no}\\
University of Luxembourg, Esch-sur-Alzette, Luxembourg\\
\email{pierrick.meaux@uni.lu}
}

	\maketitle

 \setcounter{page}{1}

\begin{abstract}
Hybrid Homomorphic Encryption (HHE) combines fully homomorphic encryption with a symmetric primitive to reduce client-side overhead in privacy-preserving computation.
In this setting, the homomorphic evaluation of the symmetric primitive constitutes a fundamental cost that directly impacts both transciphering latency and throughput.
While recent works have revisited standard ciphers such as AES under modern FHE schemes, dedicated HHE-oriented designs consistently achieve significantly better timing performance.

We introduce \emph{Simplicity}, a new stream cipher designed specifically for HHE.
Simplicity follows the filtered LFSR paradigm and is built around a new class of weightwise quadratic Boolean functions.
Unlike previously studied constructions, this class guarantees algebraic immunity at least $d+1$, enabling parameter regimes in which the immunity scales linearly with the number of variables.
We establish balancedness, derive lower bounds on nonlinearity, and provide both lower and upper bounds on algebraic immunity, yielding explicit resistance guarantees against algebraic and fast algebraic attacks.

To enable efficient homomorphic evaluation, we introduce a coding-theoretic technique for reconstructing LFSR states with bounded noise growth, based on linear codes with small covering radius.
Combined with an optimized filter-function evaluation strategy, this approach significantly reduces the number of ciphertext multiplications.

For 128-bit security parameters, Simplicity achieves a single-instance transciphering latency of 4.8 ms per bit single-threaded in its fastest configuration, representing a 7.3× improvement over Nostalgia (ToSC’25) and up to a 38.4× improvement over Transistor (CRYPTO’25), while providing stronger provable algebraic guarantees. With 2 threads, latency reduces to just 2.6 ms.
These results suggest that filtered LFSRs, when carefully dimensioned and analyzed, remain a competitive and principled foundation for HHE-oriented symmetric design.

\end{abstract}

\section{Introduction.}

Fully Homomorphic Encryption (FHE) enables arbitrary computations to be performed directly on encrypted data, offering strong privacy guarantees for outsourced and distributed computations.
However, the high computational and communication costs of FHE on the client side severely limit its direct applicability in practice.
To address these issues, Hybrid Homomorphic Encryption (HHE), introduced in~\cite{CCS:LauNaeVai11}, combines an FHE scheme with a symmetric encryption scheme.
This approach minimizes ciphertext expansion and transfers most of the cost of homomorphic evaluation from the client side to the server side.
In this setting, the homomorphic evaluation of the symmetric primitive constitutes a baseline cost of the protocol, as it must be performed regardless of the computation outsourced by the client.
Its efficiency can be measured along two complementary dimensions: throughput, which determines the cost of transciphering large amounts of data, and latency, which determines how quickly a newly received ciphertext becomes available for subsequent homomorphic computation.
The latter is particularly relevant in interactive or incremental applications, where encrypted inputs may arrive throughout the computation and transciphering therefore lies on the critical path.
Moreover, throughput can often be increased by processing several independent ciphertexts in parallel, whereas the latency of an individual transciphering cannot be reduced in this way.
Consequently, both latency and throughput constitute relevant performance metrics for HHE, with their relative importance depending on the application.

Over the last decade, it has become increasingly clear that standard symmetric primitives, while highly optimized for classical execution, are often ill-suited for emerging cryptographic applications with unconventional constraints.
This observation has motivated the design of application-specific symmetric schemes, notably for secure multiparty computation~\cite{EC:ARSTZ15,AC:AGRRT16,ESORICS:GMIMC,EC:GLRRS20,EC:GOSW23,CCS:DKRSZ22,EPRINT:AIM,C:APRR24,SAC:Pasta2}, zero-knowledge proofs~\cite{USENIX:GKRRS21,C:GHRSWW23,C:BBCPSVW23}, and schemes designed for side-channel resistance~\cite{EC:MMMS23,EC:GMMMS24,TCHES:BGM+25}.
A similar trend has emerged in the context of FHE, where numerous symmetric schemes have been proposed to reduce the noise growth induced by homomorphic evaluation or to minimize costly operations with respect to a given FHE scheme~\cite{EC:ARSTZ15,FSE:CCFLNP16,EC:MJSC16,C:Rasta,INDO:MCJS19,AC:CHKLLLMY21,EC:HKLLS22,CCS:AshMahZou22,AC:CHMS22,TCHES:Pasta,Indo:HofMeaSta23,TOSC:CCHLOS24,C:BBB+25,TOSC:CGMMP25}.
These developments reflect a broader shift away from relying exclusively on standardized primitives toward designs that explicitly account for the computational model in which they are deployed.

Standard block ciphers such as AES~\cite{Rijndael} were among the first candidates considered for hybrid homomorphic encryption~\cite{C:GenHalSma12,PKC:CorLepTib14}, and their homomorphic evaluation has been the subject of sustained research efforts for more than a decade.
Early implementations already highlighted the significant cost induced by the depth and structure of AES, motivating the exploration of alternative designs.
More recently, a series of works leveraging improvements in modern FHE schemes, in particular TFHE~\cite{AC:CGGI16}, have revisited the homomorphic evaluation of AES and achieved substantial performance gains~\cite{WHAC:CleBouSir23,ISW:WWLLL23,TCHES:BonPoiRiv24,TCHES:WLWLLW24,CIC:BBBSTY25}.
Nevertheless, despite these advances, reported evaluations still require on the order of tens of seconds in single-threaded settings to produce the first $128$-bit ciphertext block.
By contrast, several symmetric primitives designed specifically for the homomorphic setting, predominantly stream-cipher-based constructions, have reported homomorphic evaluation latencies in the millisecond range per encrypted bit.
For instance, representative designs achieve keystream evaluation in under $3$ milliseconds per bit~\cite{CCS:CDPP22,CIC:MeaParPei24}, while a number of other HHE-oriented stream ciphers report comparable latency figures or high-throughput performance~\cite{TCHES:Pasta,TOSC:CCHLOS24,TCHES:GHM25,C:BBB+25,TOSC:CGMMP25}.
This separation in performance has persisted across multiple generations of FHE schemes and successive optimization efforts, suggesting that homomorphic efficiency is largely driven by structural design choices in the symmetric primitive rather than by implementation refinements alone.

Among recent candidates for homomorphic-friendly stream ciphers, filtered Linear Feedback Shift Registers (LFSRs) stand out due to their structural simplicity and well-understood theoretical foundations.
Filtered LFSRs combine the deterministic behavior of linear feedback shift registers, whose properties have been extensively studied in sequence theory~\cite{Golomb82}, with a nonlinear filtering function.
While this paradigm was largely abandoned following the development of (fast) algebraic attacks~\cite{EC:CouMei03,C:Courtois03}, no fundamental result rules out the possibility of achieving security, provided that the construction is properly dimensioned and the filtering function exhibits sufficiently strong algebraic properties.
Nostalgia~\cite{TOSC:CGMMP25} reconsidered filtered LFSRs specifically in the HHE setting and demonstrated that, with parameters adapted to this setting, this classical paradigm can provide competitive homomorphic performance.
Carlet and Sarkar~\cite{eprint:CarSar25} have also investigated the design of filtered LFSRs with filtering functions providing provable cryptographic properties.
These developments raise the question of whether strong provable guarantees against the attacks that historically affected filtered LFSRs can be combined with the very low homomorphic evaluation cost that makes this paradigm attractive for HHE.

We address this question through two techniques of independent interest and use their combination to construct \emph{Simplicity}, a new stream cipher designed for hybrid homomorphic encryption.
First, we introduce a new subclass of weightwise quadratic Boolean functions for which we establish a provable lower bound on algebraic immunity, together with bounds on other cryptographic parameters, while retaining an efficient homomorphic evaluation.
Second, independently of the choice of filtering function, we develop a coding-theoretic technique for homomorphically reconstructing LFSR states from a small number of precomputed linear combinations.
This reduces the number of costly homomorphic operations and controls noise growth, and can in principle be applied to other LFSR-based HHE constructions.
Simplicity combines these two ingredients with an adapted homomorphic evaluation strategy, showing that stronger provable algebraic guarantees can be achieved together with very low transciphering latency.

Our concrete instantiation targets $128$-bit security and is accompanied by an end-to-end homomorphic implementation.
In its fastest configuration, Simplicity achieves a transciphering latency of $4.8$ ms per bit single-threaded, improving over Nostalgia~\cite{TOSC:CGMMP25} by a factor of $7.3$ and over Transistor~\cite{C:BBB+25} by up to a factor of $38.4$.
A configuration incorporating an additional setup phase reduces the key size to just 3.8 MiB while retaining a latency of 6.5 ms single-threaded. These results complement the high-throughput regime targeted by other recent HHE-oriented designs: rather than attempting to optimize a single universal performance metric, Simplicity explores the low-latency design space while retaining the simple and extensively studied filtered-LFSR paradigm and providing stronger provable guarantees on its filtering function.
We conclude this introduction with a technical overview of the Boolean-function construction, the coding-theoretic approach to LFSR evaluation, and their integration into the homomorphic evaluation of Simplicity.

\subsection{Technical overview}

\paragraph{Architecture and filtering function.}
Simplicity follows the classical filtered LFSR paradigm.
An $N$-bit LFSR defined by a primitive feedback polynomial generates a linear state sequence, and at each clock cycle a filtering function $f:\F_2^n \to \F_2$ is applied to $n$ publicly selected tap positions of the state to produce one keystream bit.
In contrast to standard stream ciphers, the LFSR is initialized directly with the $N$-bit secret key and no Initial Value (IV) is used.
This choice is motivated by the HHE setting: regenerating a fresh key under homomorphic encryption would incur a significant client-side cost, whereas advancing the LFSR state is publicly derivable and can therefore be performed by the server without additional client interaction.
As in~\cite{TOSC:CGMMP25}, we conservatively allow up to $2^{\lambda/2}$ keystream bits to be generated under a single key.

The filtering function is the direct sum of a linear function and a nonlinear function. The nonlinear function belongs to a new subclass of weightwise quadratic Boolean functions~\cite{DAM:MeaOza24}.
Recall that a weightwise quadratic function is defined slice-wise: for each Hamming weight $k$, the restriction of the function to the slice $\Ekn{k}{n}=\{x \in \F_2^n \mid \w(x)=k\}$ is quadratic, but the defining quadratic polynomial may depend on $k$.
Unlike the construction used in Nostalgia, where quadratic behavior is imposed on all slices, the class considered in Simplicity is constant on slices of low and high Hamming weight and quadratic only on intermediate slices (between $d$ and $n-d$).
This modification simplifies homomorphic evaluation on extremal slices and, more importantly, enables a provable lower bound on the algebraic immunity that grows linearly with $d$.

\paragraph{Provable cryptographic properties.}
The security of Simplicity relies on the algebraic structure of this new class of filtering functions.
We establish balancedness by exploiting the symmetry between opposite slices, ensuring that contributions from complementary slices cancel appropriately when $n$ is odd.
For algebraic immunity, we prove that every function in the class satisfies $\AI(f) \ge d+1$.
The lower bound follows from the fact that the function coincides with a threshold function (or its complement) on extremal slices, which prevents the existence of low-degree annihilators.
Recent results~\cite{LC:Meaux25} show that many previously studied weightwise degree-$c$ constructions~\cite{DAM:WCST14,DAM:MeaOza24,DAM:CarSar25,SAC:MeaSeuTan25} admit algebraic immunity upper bounds proportional to $O(\sqrt{c n})$, significantly constraining parameter choices for resistance against algebraic attacks.
In contrast, the present class guarantees algebraic immunity proportional to $d$, enabling parameter regimes in which $\AI(f)$ scales linearly with $n$.
We further derive upper bounds on $\AI(f)$ for certain parameter regimes by constructing explicit annihilators using periodic slice selections.
Finally, we obtain a lower bound on the nonlinearity by decomposing the Walsh transform slice by slice and bounding each contribution using known estimates for quadratic functions.
Together, these results provide explicit and provable guarantees on the key parameters governing resistance to (fast) algebraic and correlation attacks.

\paragraph{Parameter selection and concrete instantiation.}
To determine practical parameters, we implement a security estimator that evaluates the complexity of the main attacks against filtered LFSRs, using the algebraic bounds derived above and the cost model of homomorphic evaluation described in Section~\ref{sec:HomomEval}.
We explore parameter sets with $N<512$ and select instances that achieve at least $128$-bit security while minimizing the expected homomorphic latency.
Within the admissible parameter space, the feedback polynomial, tap positions, and quadratic components are chosen using publicly derived randomness.
Since all functions in the class share the same provable guarantees and homomorphic cost profile, introducing additional structure would not improve performance and could potentially weaken security.
This methodology yields a $128$-bit security instance balancing provable algebraic guarantees and efficient homomorphic evaluation; concrete parameters are provided later in the article.

\paragraph{LFSR state reconstruction.}
In the homomorphic evaluation of the filtering function, the LFSR state must be computed for each clock cycle to generate the keystream bit.
Any state of an LFSR of length $N$ is derived from linear iterations of the initial state,
potentially requiring up to $N$ homomorphic additions.
To mitigate noise growth during LFSR state evaluation, we aim to reconstruct arbitrary states using fewer additions.

This challenge is addressed via coding-theoretic techniques developed to study the covering radius.
Specifically, for a binary linear code of length $m$ and co-dimension $N$ with covering radius $t\leq N$,
any vector in $\F_2^m$ lies within Hamming distance $t$ from a certain codeword. This indicates that
any syndrome vector in $\F_2^N$ can be expressed as a sum of at most $t$ columns of the code's $N\times m$ parity-check matrix $H$.
Consequently, the ciphertext of any LFSR state can be reconstructed as a homomorphic sum of at most $t$ precomputed fresh ciphertexts
corresponding to those columns, thereby bounding the resulting noise to at most $t$ times that of a single fresh ciphertext.

For a given parameter $N$, linear codes can be chosen with covering radius $t\leq N$ at the cost of increased code length $m$.
In Section~\ref{sec:problemSt} we discuss the trade-offs among the parameters $N, t, m$ and
utilize the \textit{direct sum} approach applied to codes with covering radius $2$ from the literature that potentially have the minimum length for given co-dimensions.
This technique offers significant reductions of latency and error growth in Simplicity, at the expense of additional server-side storage of fresh ciphertexts.

\paragraph{Homomorphic Evaluation}
We implement the homomorphic evaluation of Simplicity using the TFHE scheme in leveled mode~\cite{AC:CGGI16,DBLP:journals/iacr/ChillottiGGI17,C:GenSahWat13}. Our homomorphic evaluation is structured in three levels, combining a compact optional setup phase, the coding-based LFSR evaluation introduced above, and an evaluation strategy tailored to the structure of the filtering function.

\begin{enumerate}
	\item First, we describe an optional setup phase, over somewhat larger HE parameters, that extracts the encryptions of the symmetric key from a compact representation, allowing us to have small keys with a relatively small performance impact.
	\item In the second level, similar to Nostalgia, we evaluate the LFSR update.
	Unlike Nostalgia, we use our code-based construction (described above and detailed in Section~\ref{sec:problemSt}) to reduce the number of ciphertext multiplications by up to a factor of ten.
	\item Finally, the third level consists of the filtering function evaluation. There, we carefully exploit the structure of the new family of Boolean functions to significantly reduce the number of ciphertext multiplications and the overall cost.

\end{enumerate}

\section{Preliminaries.}

Let $\mathbb{N}$ denote the set of natural numbers and $\mathbb{N}^* = \mathbb{N}\setminus\{0\}$.
For $n\in \mathbb{N}^*$, we denote by $[1,n]$ the set of all integers from $1$ to $n$, \ie $\{1,\ldots,n\}$.
For readability, we use the notation $+$ instead of $\oplus$ for addition in $\F_2$.
For a vector $v \in \F_2^n$, we denote its Hamming weight by $\w(v)$, defined as $\w(v) = |\{ i \in [1,n] \mid v_i = 1 \}|$.
We denote by $\Bn{n}$ the set of all Boolean functions from $\F_2^n$ to $\F_2$ and $\Bn{n}^*$ the subset of $\Bn{n}$ excluding the null function.

\subsection{Cryptographic properties of Boolean functions}

\begin{definition}[Balancedness]\label{def:balancedness}
	A Boolean function $f\in \Bn{n}$ is said to be balanced if $|\supp(f)|=2^{n-1}=|\supp(f+1)|$, where $\supp(f)$ denotes the support of $f$, the set $\{x\in \F_2^n \mid f(x)=1\}$.
\end{definition}

\begin{definition}[Slices of the Boolean hypercube]\label{def:slices}
	For $k \in [0,n]$, we define the $k$-th slice of the $n$-dimensional Boolean hypercube as the set $\Ekn{k}{n} = \{x \in \F_2^n \mid \w(x) = k\}$.
\end{definition}

\begin{definition}[Walsh transform, restricted Walsh transform]\label{def:walsh_transform}
	The Walsh transform at $a \in \F_2^n$ of a Boolean function $f\in\BN$ restricted to a subset $S\subseteq \F_2^n$ is defined as:
	\[  \wt{f,S} (a) = \sum_{x\in S} (-1)^{f(x)+a \cdot x}.\]
	The (unrestricted) Walsh transform of $f$ is then defined as $\wt{f}=\wt{f,\F_2^n}$. For any integer $k$, we also set $\wt{f,k}=\wt{f,\Ekn{k}{n}}$.
\end{definition}

\begin{definition}[Nonlinearity, \eg, \cite{Carlet20}]%
	\label{def:nl}
	The nonlinearity $\NL(f)$ of a Boolean function $f\in \BN$ is the minimum Hamming distance between $f$ and all the affine functions in $\BN$:
	\[
	\NL(f) = \min\{ \hd(f,g):g\in\BN,\degg(g)\leq 1\},
		\]
	where the Hamming distance between $f$ and $g$ is defined as $\hd(f,g)=|\{x\in\F_2^n:f(x)\neq g(x)\}|$. Alternatively, the nonlinearity of $f\in\BN$ can also be defined in terms of its Walsh transform: %
	\[
	\NL(f) = 2^{n-1}- \frac{1}{2} \max_{a\in \F_2^n}{|\wt{f}(a)|}.
	\]
\end{definition}

The study of cryptographic properties of Boolean functions
restricted to subsets of $\F_2^n$, in particular to the
slices $\Ekn{k}{n}$, was initiated in~\cite{TOSC:CMR17}
in the context of the FLIP stream cipher.
The restricted Walsh transform has subsequently been used
to investigate the nonlinearity of weightwise perfectly
balanced functions~\cite{C2SI:GinMea23}.

\begin{definition}[Algebraic Normal Form, algebraic degree]\label{def:anf}
	We call Algebraic Normal Form (ANF) of a Boolean function $f\in\BN$ its unique representation as an element of the ring $\F_2[x_1,\dots,x_n]/(x_1^2+x_1,\dots,x_n^2+x_n)$, and we express it as follows:
	\[
	f(x_1,\dots,x_n)= \sum_{I \subseteq [1,n]} a_I \left( \prod_{i \in I} x_i \right),
	\]
	where $a_I\in \F_2$. The algebraic degree of $f$ is defined by $\degg(f)=0$ in case $f$ is the null function, and $\degg(f)=\max\{ |I|:I\subseteq[1,n],a_I=1\}$ otherwise.
\end{definition}

\begin{definition}[Annihilator, algebraic immunity~\cite{EC:MeiPasCar04}] \label{def:ai}
	Let $f\in\BN$ be a Boolean function. Then a function $g\in\BN^*$ is called an annihilator of $f$ if it satisfies $fg=0$. The algebraic immunity of $f$ is then defined as:
	\[ \AI(f) = \min\{ \degg(g):\text{$g\in\BN^*$ is an annihilator of $f$ or $f+1$}\}.\]
\end{definition}

\begin{definition}[Fast algebraic immunity, \eg, \cite{EC:ACGKMR06,IEEE:LiuLinPei11,DCC:CarTan15}]\label{def:FAI}
	The fast algebraic immunity of a Boolean function $f\in \BN$ is defined as:
	\[
	\FAI(f)=\min \{ 2 \AI(f), \min\{\degg(g)+ \degg(fg):g\in\BN,1\leq\degg(g)<\AI(f)\}\}.
	\]
\end{definition}

\subsection{Families of Boolean functions and their parameters}

Recall that the Boolean symmetric functions in $n$ variables are those that are constant on the slice $\Ekn{k}{n}$ for every $k\in [0,n]$.
This class of functions has been thoroughly studied in the context of cryptography, see \eg \cite{IEEE:Carlet04,IEEE:CanVid05,INDO:BraPre05,DM:SarMai07,IEEE:QFLW09,IEEE:CheLu11,Latin:Meaux19,CCDS:Meaux21,IEEE:CarMea21}.
In this article, the symmetric functions that we consider will mainly be the slice indicator and the threshold functions.
\begin{definition}[Symmetric Functions]\label{def:sym}
	Let $n\in \N^*$, the Boolean symmetric functions are the functions which are constant on each $\Ekn{k}{n}$ for $k\in [0,n] $.
	We distinguish families of symmetric functions:
	\begin{itemize}
		\item Slice indicator functions. Let $k\in [0,n]$, the indicator function of the slice of weight $k$ is defined as:
		\[ \forall x\in \mathbb{F}_2^{n}, \quad \phikn{k}{n}(x) = \left\{
		\begin{array}{l l}
		1 & \quad \text{ if } \w(x) =k, \\
		0 & \quad \text{ otherwise. }
		\end{array} \right. \]
		\item Elementary symmetric functions. Let $i\in [0,n]$, the elementary symmetric function of degree $i$ in $n$ variables, denoted $\sigma_{i,n}$, is the function whose ANF contains all monomials of degree $i$ and no monomials of other degrees.
		\item Threshold Functions. Let $d\in [0,n+1]$, the threshold function of threshold $d$ is defined as:
		\[ \forall x\in \mathbb{F}_2^{n}, \quad \thr{d}{n}(x) = \left\{
		\begin{array}{l l}
		0 & \quad \text{ if } \w(x) <d, \\
		1 & \quad \text{ otherwise. }
		\end{array} \right. \]
	\end{itemize}
\end{definition}

We recall cryptographic properties of symmetric functions used in this article.

\begin{property}[cryptographic properties of threshold functions \eg \cite{IEEE:CarMea21}]\label{prop:threshold}
Let $n,d\in \N$ such that $d\in [0,n+1]$, the threshold function $\thr{d}{n}$ satisfies the following properties:
\begin{itemize}
	\item $\AI(\thr{d}{n})=\min(d,n-d+1)$;
	\item $\thr{d}{n}$ is balanced if and only if $2d=n+1$.
\end{itemize}

\end{property}

\begin{property}[Theorem $2$ ~\cite{LC:Meaux25}]
	\label{prop:symPeriodic}
	Let $n\in \N^*$, $r\in [0,\lfloor \log(n) \rfloor]$ and $k\in [0,2^r-1]$, the $n$-variable Boolean symmetric function:
	\[f=\sum_{{i=0}\atop{i \equiv k \mod 2^r}}^{n} \phikn{i}{n},\]
	is such that $\degg(f)=2^r -1$.
\end{property}

In the following, we recall the concept of WeightWise degree-$d$ (WWdd) function, since it plays a central role in our main construction.
Some WWdd functions have been studied for their cryptographic properties in~\cite{DAM:WCST14,DAM:MeaOza24,SAC:MeaSeuTan25,LC:Meaux25}, with a stream cipher instantiated with a function from this class in~\cite{TOSC:CGMMP25}.

\begin{definition}[Weightwise degree-$d$ functions (\cite{DAM:GinMea22})]\label{def:WWdegD}
	Let $n \in \N^*$.
	A Boolean function $f : \F_2^n \to \F_2$, written as $f = \sum_{k=0}^n f_k \phikn{k}{n}$, is called \emph{weightwise degree-$d$} (WWdd) if and only if, for each $k \in [0,n]$, the restriction $f_k$ coincides with a function of degree at most $d$ over $\Ekn{k}{n}$.

	The set of weightwise degree-$d$ functions in $n$ variables is denoted by $\WD{d}{n}$.
\end{definition}

We recall from~\cite{SAC:MeaSeuTan25} notions for the nonlinearity of WWd2 functions.

\begin{definition}
	For an integer $n\geq 0$ and an integer $r\in[0,n/2]$, we define the Boolean function $d_{r,n}\in\BN$ by:
	\[
	d_{r,n}(x)=\sum_{i=1}^r x_{2i-1} x_{2i}.
	\]
	Further, for an integer $k$ and a binary vector $a\in\F_2^n$, we define:
	\[
	\Dtkna{r}{k}{n}{a}=\wtk{d_{r,n}}{k}(a)=\sum_{x\in \Ekn{k}{n}} (-1)^{d_{r,n}(x) +a\cdot x}.
	\]
\end{definition}

\begin{property}[Theorem $3$ ~\cite{SAC:MeaSeuTan25} ]\label{prop:nl}
	Let $n\geq 0$ be an even integer, and let $r\in[0,n/2]$. We define $\lambda=r/n$ and $\mu$ as:
	\[
	\mu=\mu(\lambda)=
	\begin{cases}
	\frac{\lambda+1}{2}+\frac12\log_2\left(\frac{\left(-\lambda^2+2\lambda+\lambda\sqrt{\lambda^2-4\lambda+2}\right)^\lambda}{\left(1-\lambda+\sqrt{\lambda^2-4\lambda+2}\right)^{2\lambda-1}}\right)&\text{if $\lambda>\frac 16$,}\\
	1-\lambda&\text{if $\lambda\leq\frac 16$.}\\
	\end{cases}
	\]
	Then, for all $a\in\F_2^n$ and all $k\in[0,n]$, the following hold:
	\[
	|\Dtkna rkna|\leq 2^{\mu n}\quad \text{and} \quad  |\wt{d_{r,n}}(a)|\leq 1+n\cdot 2^{\mu n}.
	\]
\end{property}
We add a corollary for the case $n$ odd. %

\begin{corollary}\label{cor:nl-all-n}
	Let $n\geq 2$ and $r\in[0,\lfloor n/2\rfloor]$. Let $\mu$ be the function defined in Property~\ref{prop:nl}, and set
	\[
	B_{r,n}=
	\begin{cases}
	2^{\mu(r/n)n}, & \text{if $n$ is even},\\
	2^{1+\mu(r/(n-1))(n-1)}, & \text{if $n$ is odd}.
	\end{cases}.\]
	Then, for all $k\in[0,n]$ and $a\in\F_2^n$,
	\(
	\left|\Dtkna{r}{k}{n}{a}\right|\leq B_{r,n}.
	\)
\end{corollary}

\begin{proof}
	If $n$ is even, the result follows directly from Property~\ref{prop:nl}.
	Suppose now that $n$ is odd and let $m=n-1$. Write
	$a=(a',a_n)\in\F_2^m\times\F_2$. Since $r\leq\lfloor n/2\rfloor=m/2$, the function
	\[
	d_{r,n}(x_1,\ldots,x_n)
	=
	\sum_{i=1}^r x_{2i-1}x_{2i}
	\]
	does not depend on $x_n$ and coincides with $d_{r,m}$ on the first $m$ variables. Splitting the sum defining $\Dtkna{r}{k}{n}{a}$ according to the value of $x_n$ gives
	\[
	\Dtkna{r}{k}{n}{a}
	=
	\Dtkna{r}{k}{m}{a'}
	+
	(-1)^{a_n}\Dtkna{r}{k-1}{m}{a'},
	\]
	where a sum over a slice of weight outside $[0,m]$ is understood to be zero. Therefore,
	\[
	\left|\Dtkna{r}{k}{n}{a}\right|
	\leq
	\left|\Dtkna{r}{k}{m}{a'}\right|
	+
	\left|\Dtkna{r}{k-1}{m}{a'}\right|.
	\]
	Since $m$ is even, Property~\ref{prop:nl} yields
	\[
	\left|\Dtkna{r}{k}{n}{a}\right|
	\leq
	2\cdot 2^{\mu(r/m)m}
	=
	2^{1+\mu(r/(n-1))(n-1)}
	=
	B_{r,n},
	\]
	which concludes the proof.

\end{proof}

\subsection{Filtered Linear Feedback Shift Register}\label{sec:cryptanalysis}
In this part we recall the main definitions regarding (binary) filtered LFSR and their security.

\subsubsection{LFSR and filtered LFSR, definitions}

\begin{definition}[Binary Linear Feedback Shift Register (LFSR) \label{def:LFSR}]
	A binary Linear Feedback Shift Register (LFSR) of length $N$ is defined by:
	\begin{itemize}
		\item an $N$-bit state $(s_0, s_1, \dots, s_{N-1}) \in \F_2^N$,
		\item and a feedback polynomial
		\[
		P(x)=c_0+c_1x+\cdots+c_{N-1}x^{N-1}+x^N
		\in\F_2[x],
		\]
	\end{itemize}
	where each $c_i\in\F_2$.
	At each clock cycle, the register is updated as
	\[
	(s_0^{(t+1)},\ldots,s_{N-1}^{(t+1)})
	=
	\left(
	s_1^{(t)},\ldots,s_{N-1}^{(t)},
	\sum_{i=0}^{N-1} c_i s_i^{(t)}
	\right).
	\]
\end{definition}

\begin{definition}[Filtered Linear Feedback Shift Register \label{def:filteredLFSR}]

A binary filtered linear feedback shift register (filtered LFSR) is composed of:
\begin{itemize}
	\item a binary LFSR (see Definition~\ref{def:LFSR}) of length $N$, defined by its state vector and a feedback polynomial.
	\item an $n$-variable Boolean function $f$, called the filter function,
	\item a fixed set of $n$ tap positions \( 0 \leq i_1 < i_2 < \dots < i_n <N \).
\end{itemize}
At each clock cycle $t$, the LFSR state is updated according to the feedback rule, and the output bit is computed as
\[
z_t = f\left( s_{i_1}^{(t)}, s_{i_2}^{(t)}, \dots, s_{i_n}^{(t)} \right),
\]
where \( s_j^{(t)} \) denotes the $j$-th bit of the LFSR state at time $t$.
The resulting sequence \( (z_t)_{t \geq 0} \) forms the output keystream.
\end{definition}

This part summarizes the formulas and asymptotic expressions used to evaluate the security of filtered LFSR constructions against the main classes of known attacks.
It is based on the attacks referenced on filtered LFSR from the book~\cite{Carlet20}, and the analysis of the recent filtered LFSR design Nostalgia~\cite{TOSC:CGMMP25} where the key and filter sizes are larger than the one considered in the early 2000s.

For combinatorial convenience, we define
\[
D_d^N = \sum_{i=0}^{d} \binom{N}{i},
\qquad
E_e^N = \sum_{i=0}^{e} \binom{N}{i},
\]
which represent the number of monomials of degree at most $d$ (respectively $e$) over $N$ (binary) variables.

\subsubsection{Algebraic and fast algebraic attacks}

Algebraic attacks and fast algebraic attacks on filtered LFSRs were introduced by Courtois and Meier~\cite{EC:CouMei03} and Courtois~\cite{C:Courtois03}, respectively, and are among the most powerful attacks on such generators.
The objective of an algebraic attack, as defined in~\cite{EC:CouMei03}, is to construct an overdefined system of algebraic equations whose unknowns correspond to the initial LFSR state bits.
This system is typically solved using Gaussian elimination after linearization.
The main idea is to find a nonzero function $g$ such that both $g$ and $h = gf$ have low algebraic degrees, enabling the generation of multiple equations of small total degree $d$.
The resulting system can then be solved using linearization, Gröbner-basis methods (\eg~\cite{Fau99,Fau02}), or SAT solvers, although only the linearization approach admits simple complexity estimates.

In practice, assume $g$ is taken as a nonzero annihilator of $f$ or $f+1$ of minimal degree, implying $\degg(g)= \AI(f)$.
The adversary then obtains a system of equations from the keystream containing monomials of degree at most $\AI(f)$ in the key variables.
After linearization, this gives a system of dimension
$D_{\AI(f)}^N = \sum_{i=0}^{\AI(f)} \binom{N}{i}$, leading to the time complexity
\[
\mathcal{O}\big((D_{\AI(f)}^N)^{\omega}\big),
\]
where $\omega$ denotes the linear-system solving exponent ($2\leq\omega\leq 3$).

Fast algebraic attacks~\cite{C:Courtois03,C:HawRos04} are refined variants that still rely on the relation $gf=h$, but search for a low-degree function $g$ of degree $e$ (with $e<\AI(f)$) and $h=gf$ (with $\deg(h)\ge \AI(f)$) of low degree $d$.
The attacker then performs an offline elimination of monomials of degree greater than $e$ by exploiting the feedback relations of the LFSR.
According to the analysis of~\cite{EC:ACGKMR06}, the generic time complexity of fast algebraic attacks is:
\[
\mathcal{O}\!\big(D_d^N \log^2_2(D_d^N)+ E_e^N D_d^N \log_2(D_d^N) +(E_e^N)^\omega\big).
\]
Since $e=\degg(g)\ge1$ implies $E_e^N\ge N$ and $d=\degg(fg)\ge \AI(f)$ for $0<\degg(g)<\AI(f)$ implies $D_d^N\ge D_{\AI(f)}^N$,
this yields a conservative lower bound on the complexity of any such fast algebraic attack in terms of the algebraic immunity alone.
For a target security parameter $\lambda$, the filtering function should thus satisfy
\[
\mathcal{O}\big((D_{\AI(f)}^N)^{\omega}\big) > 2^{\lambda}
\quad\text{and}\quad
\mathcal{O}\!\big(D_{\AI(f)}^N \log_2^2(D_{\AI(f)}^N) + N D_{\AI(f)}^N\log_2(D_{\AI(f)}^N) + N^{\omega}\big) > 2^{\lambda}.
\]

\subsubsection{Correlation and fast correlation attacks}\label{subsec:corrAttacks}

Correlation attacks, first described by Siegenthaler~\cite{Siegenthaler85} and later extended in~\cite{EC:MeiSta88,EC:CheSme91}, exploit the statistical dependence between the LFSR outputs and the output of the filtering function.
A keystream sequence $s$ can be viewed as a noisy version of a linear sequence $\ell$, allowing the use of error-correcting techniques to reconstruct $\ell$.
This is modeled as transmission over a binary symmetric channel, with an error probability determined by the Hamming distance between $f$ and its best affine approximation.
In the framework of~\cite{Carlet20}, the decoding-based approaches of~\cite{EC:MeiSta88,EC:CheSme91} are considered, using parity-check polynomials of bounded degree and at most $t\ge3$ nonzero coefficients.

From the analysis in~\cite{EC:CanTra00}, the main complexity estimates for this family of attacks are:
\[
D= 2^{\frac{N}{t-1}}\!\left(\frac{1}{2\varepsilon}\right)^{\!\frac{2(t-2)}{t-1}},
\qquad
P= \frac{D^{\,t-2}}{(t-2)!},
\qquad
T=2^{\frac{N}{t-1}}\!\left(\frac{1}{2\varepsilon}\right)^{\!\frac{2t(t-2)}{t-1}},
\]
where $D$ is the data complexity, $\varepsilon = \frac{2^{n-1}-\NL(f)}{2^n}$ the bias, $P$ the precomputation time, and $T$ the online time complexity.
These expressions make it possible to derive the minimal value of $\NL(f)$, or equivalently the maximal acceptable bias $\varepsilon$, required for a given $(N,n,t,\lambda)$ configuration.
For a target security parameter $\lambda$ we ensure that for all possible values of $t$ the attack requires $T>2^\lambda$ or $D> 2^{\lambda/2}$.

\subsubsection{Other attacks}

Other attacks applicable to filtered LFSRs, discussed in~\cite{Carlet20}, generally yield higher complexities than those above.
The linearization attack is always weaker than the algebraic attack since, for any Boolean function, $\AI(f) \le \degg(f)$.
Rønjom--Helleseth attack~\cite{IEEE:RojHel07}, later refined in \eg~\cite{IEEE:GRHH11,DCC:Ronjom17}, exploits the linear complexity of the sequence produced by the filtered LFSR. While this linear complexity may depend on the particular filtering function and LFSR, it is in general difficult to determine exactly. In the absence of additional exploitable structure, the attack is therefore commonly evaluated using the degree-based bound	$D_{\deg(f)}^N$.
This quantity consequently provides the standard estimate that we use when assessing resistance to this family of attacks. Since $\AI(f)\leq\deg(f)$, $D_{\AI(f)}^N$ provides a lower bound on this estimate.

Time/memory/data trade-off attacks~\cite{AC:BirSha00} can also apply to stream ciphers.
To prevent them, it is recommended to choose an LFSR length at least twice the target security level, \ie $N\ge 2\lambda$.

Monomial-mapping attacks~\cite{FSE:CanRot16} consider the univariate representation of the filtered LFSR over $\F_{2^N}$ and search for alternative representations, through mappings $x\mapsto x^k$, exhibiting exploitable correlations. Such attacks require identifying a favorable monomial mapping and the corresponding correlation; no generic method is known to derive them efficiently from a filtering function given in multivariate form, especially as the univariate representation is defined over $\F_{2^N}$ and thus scales with the LFSR length rather than with the number of filter inputs. We therefore do not consider these attacks further, as no such exploitable representation is known for the large-state filtered-LFSR setting considered in this work.

Finally, differential attacks on stream ciphers~\cite{eprint:BihDun07} require the attacker to induce related internal states, for instance through related IVs, keys, or initial states. Our construction has no IV and does not provide such related-state queries in the considered attack model.

\subsection{Fully Homomorphic Encryption}\label{sec:fhe}
Numerous approaches for homomorphically evaluating symmetric ciphers have been explored in the literature \eg~\cite{INDO:HofMeaRic20,AC:CHKLLLMY21,TCHES:Pasta,TCHES:GHM25,TOSC:CGMMP25}.
Among them, leveled-GSW/TFHE~\cite{C:GenSahWat13,DBLP:journals/iacr/ChillottiGGI17} approaches are known for enabling small latency at the cost of reasonably large ciphertexts~\cite{TCHES:GHM25,TOSC:CGMMP25}. In this work, we adopt them in addition to techniques for ciphertext compression (which will be discussed in Section~\ref{sec:HomomEval}).
Throughout this work, we use the hat modifier to indicate variables associated to the FHE scheme. Let $\ring_{\fhe{q}} = \mathbb{Z}_{\fhe{q}}/(X^{\hat{N}}+1)$ be a cyclotomic ring with a power-of-two conductor $2\hat{N}$, we define:

\begin{definition}[Module-LWE encryption]\label{def:mlwe}
	For parameters $\xi = (\ring, \fhe{r}, \fhe{N}, \fhe{q}, \fhe{p}, \sigma)$, a Module-LWE (MLWE) ciphertext encrypting a message $m \in \ring_{\fhe{p}}$ with a secret key $\fhe{s} \in \ring_{\fhe{q}}^{\fhe{r}}$, denoted $\mlwe_{\xi}(m)$, is a vector $(a, b) \in \ring_{\fhe{q}}^{\fhe{r}} \times \ring_{\fhe{q}}$, such that $\left\lfloor \frac{\fhe{p}}{\fhe{q}}(b - \langle a, \fhe{s} \rangle) \right\rceil = m$ with high probability. Additionally, we define:

	\begin{itemize}
		\item LWE (Learning With Errors) ciphertexts: a subclass of MLWE such that $\ring_q = \mathbb{Z}_q$.
		\item GSW ciphertexts: let $(\fhe{\ell}, \fhe{\beta})$ be parameters defining a gadget decomposition~\cite{EC:MicPei12,AC:CGGI16}, a GSW ciphertext encrypting $m \in \ring$ is a vector of $\fhe{\ell}(\fhe{r} + 1)$ MLWE ciphertexts encrypting $[w_j m \fhe{\beta}^i]_{j \in [0,\fhe{r}], i\in [0,\fhe{\ell})}$, where $w = [1, -\fhe{s}_0, \dots, -\fhe{s}_{\fhe{r}-1}]$. This structure is needed for enabling GSW-style ciphertext multiplications. We detail it for completeness, but we note they can be viewed as a black box through most of this work.
	\end{itemize}
\end{definition}

\subsubsection{Arithmetic} The module structure enables the evaluation of linear arithmetic over these ciphertexts. More precisely, any ciphertext with the same parameters can be added element-wise or multiplied by elements $z \in \ring$. Ciphertext multiplications are only defined with at least one GSW operand\footnote{We note that multiplication can be performed in other ways (e.g. BFV multiplication), and we are limiting our description to only leveled-TFHE-style FHE.}, but don't require \emph{exactly} the same parameters:
\begin{itemize}
	\item External Products: $\gsw_{\xi_0}(m_0) \odot \mlwe_{\xi_1}(m_1) \mapsto \mlwe_{\xi_1}(m_0m_1)$
	\item Internal Products: $\gsw_{\xi_0}(m_0) \boxdot \gsw_{\xi_1}(m_1) \mapsto \gsw_{\xi_1}(m_0m_1)$
\end{itemize}

\subsubsection{Ciphertext operations} Considering the restrictions in the type of operations we can perform over each ciphertext, we define a set of additional operations required by our construction.

\begin{itemize}
	\item \textsc{LWE.Extract}$(c, k)$~\cite{AC:CGGI16}: Given a ciphertext $c \in \mlwe_{\xi}(\sum_{i=0}^{\fhe{N}-1}m_iX^i)$ and an integer $ k \in [0, N)$, returns $\lwe_{\xi}(m_k)$
	\item \textsc{MLWE.Extract}$(c, k)$: Given a ciphertext $c \in \gsw_{\xi}(m)$, returns $\mlwe_{\xi}(m)$
	\item \textsc{MLWE.Repack}$(c_i, \mathsf{KSK})$: Given a \textit{key switching key}\footnote{Key switching keys are MLWE ciphertexts encrypting functions of the secret key.} $\mathsf{KSK}$, and a list of $k$ ciphertexts $c_j \in \mlwe_{\xi}(\sum_{i=0}^{\fhe{N} - 1}m_{j,i}X^i)$ for some power of two $k|N$, returns a ciphertext $\mlwe_{\xi}(\sum_{i=0}^{k-1}m_{i,0} X^{i\fhe{N}/k})$. We note that different types of MLWE repacking procedures are available in the literature, most of them performed using Packing Key Switching~\cite{AC:CGGI16,micciancio_ring_2018}. In this work, we use the method recently proposed by~\cite{lee_homomorphic_2026}, which gives the repacking structure described above -- \emph{i.e.}, $[\sum_{i=0}^{\fhe{N}-1}m_{j,i}X^i]_{j\in[0,k)} \mapsto \sum_{i=0}^{k-1}m_{i,0} X^{i\fhe{N}/k}$.
	\item \textsc{GSW.InnerProd}$(C, A)$: Given a list $C_i \in \gsw_{\xi}(m_i)$ for $i \in [0, k)$ of $k$ GSW ciphertexts, and a vector $A \in \mathbb{Z}_{k}^{w \times 2}$ of $w$ cleartext integer tuples, it produces a ciphertext $c \in \mlwe_{\xi}(m' = m'_0 + \sum_{i=1}^{\fhe{N} - 1} m'_i X^i)$ encrypting, in the constant term of $m'$, the inner product $m'_0 = \sum_{\{i,j\}\in A} m_im_j$. We note this procedure only requires a single external product and is detailed right below.

\end{itemize}
Algorithm~\ref{alg:he:inner_prod} describes the  implementation of \textsc{GSW.InnerProd}. Notice that the computation only takes a single external product and outputs an MLWE ciphertext encrypting the inner product in the constant term $m'_0$. The other monomials of the output (\emph{i.e.}, $\sum_{i=1}^{\fhe{N} - 1} m'_i X^i$) are not relevant for our computation. We describe this implementation based on the techniques from~\cite{TOSC:CGMMP25}, but we note similar algorithms are common in the FHE literature~(\emph{e.g.}, \cite{chillotti_improved_2021}).

\begin{algorithm}[ht]
	\caption{Homomorphic evaluation of an inner product (\textsc{GSW.InnerProd})}\label{alg:he:inner_prod}
	\begin{algorithmic}[1]
		\Require A list $C_i \in \gsw_{\xi}(m_i)$ for $i \in [0, k)$ of GSW ciphertexts.
		\Require A vector of tuples $A \in \mathbb{Z}_{k}^{w \times 2}$.
		\Ensure A ciphertext $c \in \mlwe_{\xi}(m' = m'_0 + \sum_{i=1}^{\fhe{N} - 1} m'_i X^i)$ encrypting, in the constant term of $m'$, the inner product $m'_0 = \sum_{\{i,j\}\in A} m_im_j$ defined by the tuples in the vector A.
		\State $p_0 \gets \gsw(0)$
		\For{$i=0$ to $k - 1$}
		\State $p_0 \gets p_0 + C_i \cdot X^i$
		\EndFor

		\State $p_1 \gets \mlwe(0)$
		\For{$j=0$ to $w$}
		\State $t_0, t_1 \gets A_j$ \Comment{t gets $j$-th tuple in A}
		\State $p_1 \gets p_1 + \textsc{MLWE.Extract}(C_{t_1}) \cdot X^{-t_0}$
		\EndFor \\
		\Return $(p_0 \odot p_1)$
	\end{algorithmic}
\end{algorithm}

\subsection{Filtered-LFSR-based transciphering}

Our HE evaluation approach is partially based on Nostalgia~\cite{TOSC:CGMMP25}, which introduced the 2-level GSW-based approach below. The differences with our proposal will be described in Section~\ref{sec:HomomEval}. For a full description, see Section~6 of~\cite{TOSC:CGMMP25}.

\begin{itemize}
	\item \textbf{LFSR step} For a round $j \in \mathbb{N}$, given the fresh GSW encryption of the secret key, it produces a GSW encryption of the new LFSR bit for round $j$. The core idea is to avoid updating the LFSR iteratively round-by-round (as one would normally do on cleartext computation), which would increase the HE noise too quickly. Instead, for the given round $j$, they precompute a feedback polynomial $p'_j$ and generate a new bit as a linear combination of the fresh encryption of initial LFSR state. This linear combination is long, and requires an average of 512 internal products to be computed.
	\item \textbf{Filter Function} The filter function receives the current LFSR state, encrypted as GSW ciphertexts, and produces an LWE encryption of the respective output for that state. Their implementation consists of evaluating each possible quadratic function as an inner product, following a procedure similar to Algorithm~\ref{alg:he:inner_prod}. Once every function is computed, they repack all results in a single MLWE ciphertext using the Packing Key Switching from~\cite{AC:CGGI16}, and select the correct result by multiplying the repacked ciphertext by $X^{-h}$, where $h$ is the hamming weight of the state.
\end{itemize}

\section{Instantiating Simplicity}\label{sec:simplicity}

In this part we explicitly describe the different components of the filtered LFSR Simplicity.
In section~\ref{subsec:newclass} we introduce a new class of Boolean functions and bound the main cryptographic parameters of functions from this class.
In Section~\ref{subsec:param} we show our method to determine the parameters of the filtering function and the LFSR size to guarantee the complexity of the attacks described in Section~\ref{sec:cryptanalysis}.
Finally, we describe our methodology to determine the other parameters and instantiate Simplicity.

\subsection{New class of filtering functions}\label{subsec:newclass}

In this section, we introduce a new class of Boolean functions specifically designed for use as filtering functions in a homomorphism-friendly setting.
This class forms a subclass of weightwise quadratic functions, which have already been considered for their suitability in homomorphic contexts~\cite{DAM:MeaOza24,SAC:MeaSeuTan25}, notably in the stream cipher Nostalgia~\cite{TOSC:CGMMP25}.
Unlike previously studied weightwise quadratic functions, which are defined as quadratic on each individual slice, the functions we consider here are instead constant on slices of low and high Hamming weight.
This distinction offers two main advantages over earlier constructions.
First, it enables a simpler homomorphic evaluation on these slices, leading to improved latency in the transciphering process (see Section~\ref{sec:HomomEval}).
Second, it admits a provable lower bound on the algebraic immunity that grows linearly with $d$.
Recent results from~\cite{LC:Meaux25} show that most subfamilies of weightwise degree-$d$ functions studied so far have an upper bound on algebraic immunity that grows proportionally to the square root of $n$ (specifically, $3\sqrt{n}$ for the Hidden Weight Bit Function and $3\sqrt{2n}$ for the filter used in Nostalgia).
In contrast, we establish a lower bound on the algebraic immunity of all functions in the new class.%

\begin{definition}\label{def:our_function}
	Let $n \in \N^*$ and $d,r \in \N$ such that $d < n/2$ and $r \le n/2$.
	We denote by $\classf{n}{d}{r}$ the set of $n$-variable Boolean functions $f$ of the form
	$$
	f(x) = \sum_{k=0}^n \phikn{k}{n}(x) f_k(x),
	$$
	where
	$$
	f_k(x)=
	\begin{cases}
	0, & \text{if } k \le d,\\
	1, & \text{if } k \ge n-d,\\
	q_k(x), & \text{if } d < k \le n/2, \\
	1 + q_{n-k}\bigl(P_k(x + 1_n)\bigr), & \text{if } n/2 < k < n-d,
	\end{cases}
	$$
	and where:
	\begin{itemize}
		\item each $q_k$ is the sum of an affine function and the direct sum of $r$ quadratic terms;
		\item each $P_k$ is a permutation of the coordinates,\ie an element of $\mathcal{S}_n$.
	\end{itemize}
\end{definition}

We study the main cryptographic properties for functions in the class $\classf{n}{d}{r}$, namely the balancedness, algebraic immunity, and nonlinearity.
We start with the balancedness property.

\begin{proposition}[Balancedness]\label{prop:bal}
	Let $n$ be an odd integer.
	Then for all $f \in \classf{n}{d}{r}$, the function $f$ is balanced.
\end{proposition}

\begin{proof}
	To prove that $f$ is balanced, it suffices to show that for every pair of opposite slices $\Ekn{k}{n}$ and $\Ekn{n-k}{n}$ with $k \in [0,n/2[$, we have
	$$
	|\supp(f) \cap (\Ekn{k}{n} \cup \Ekn{n-k}{n})|
	=
	\binom{n}{k}
=
	|\supp(f+1) \cap (\Ekn{k}{n} \cup \Ekn{n-k}{n})|.
	$$
	Since $n$ is odd, this condition is sufficient to guarantee that $f$ is balanced because
	$$
	\sum_{k=0}^{\lfloor n/2 \rfloor} \binom{n}{k} = 2^{n-1}.
	$$
	We do a case disjunction based on the value of $k$.

	\noindent
	\textbf{Case 1: $k \in [0,d]$.}
	In this case, $f(x)=0$ for all $x \in \Ekn{k}{n}$ and $f(x)=1$ for all $x \in \Ekn{n-k}{n}$. Hence
	$$
	|\supp(f) \cap (\Ekn{k}{n} \cup \Ekn{n-k}{n})|
	= |\Ekn{n-k}{n}|
	= \binom{n}{k}.
	$$

	\noindent
	\textbf{Case 2: $k \in [d+1,\lfloor n/2 \rfloor]$.}
	For all $x \in \Ekn{k}{n}$, we have $f(x) = f_k(x) = q_k(x)$, and
	$$
	f(1_n + x)
	= f_{n-k}(1_n + x)
	= 1 + q_k(P_{n-k}(x)).
	$$
	Thus, denoting 	$|\supp(f) \cap \left( \Ekn{k}{n} \cup \Ekn{n-k}{n} \right)|$ by $S$:
		\begin{align*}
	S&= |\{x\in \Ekn{k}{n} \mid q_k(x)=1\}|+ |\{x\in \Ekn{k}{n} \mid q_k(P_{n-k}(x))=0\} |\\
	&=
	|\{x\in \Ekn{k}{n} \mid q_k(x)=1\}|+ |\{P_{n-k}^{-1}(x)\in \Ekn{k}{n} \mid q_k(x)=0\} |\\
	&=|\{x\in \Ekn{k}{n}\}|=\binom{n}{k}.
	\end{align*}

	In all cases, the contribution of each pair of opposite slices is exactly $\binom{n}{k}$. Summing over all $k \in [0,n/2[$ yields	$|\supp(f)| = 2^{n-1}$, so $f$ is balanced.
\end{proof}

Then, we analyze the algebraic immunity of the functions in this subclass.
We show that their AI is at least $d+1$, which makes it possible to construct functions within this class whose AI is proportional to $n$, in contrast to the HWBF and previously studied weightwise quadratic functions, whose immunity is proportional to $\sqrt{n}$.
This relationship between $n$ and $d$ is crucial for identifying functions with sufficient AI to resist (fast) algebraic attacks, even for smaller parameter pairs $(n, N)$ than those used in Nostalgia.
We also apply the strategy developed in~\cite{LC:Meaux25} to derive an upper bound on the algebraic immunity of certain functions within the new class.

\begin{proposition}[Lower bound on the algebraic immunity]\label{prop:AIlowbound}
	Let $n \in \N^*$.
	Then, for all $f \in \classf{n}{d}{r}$, we have:
	$$
	\AI(f) \ge d + 1.
	$$
\end{proposition}

\begin{proof}
	We argue by contradiction. Assume that there exists $g\ne 0 \in \BN$ such that
	$\degg(g) \in [0,d]$ and either $g f = 0$ or $g(f+1) = 0$.

	We first consider the case $g f = 0$. By the definition of $\classf{n}{d}{r}$,
	we have $\Ekn{k}{n} \subseteq \supp(f)$ for all $k \in [n-d,n]$. Hence, if
	$g f = 0$, then $g$ must vanish on all these slices, so $g \thr{n-d}{n} = 0$.
	Since $d < n/2$, using Property~\ref{prop:threshold} we get
	$$
	\AI(\thr{n-d}{n}) = \min(n-d,d+1)=d+1
	$$
	, no nonzero Boolean function of degree at most $d$ can be an
	annihilator of $\thr{n-d}{n}$, and therefore none can be an annihilator of $f$.
	This contradicts the existence of such a $g$ with $g f = 0$.

	We now consider the case $g(f+1) = 0$. By a similar argument, the definition of
	$\classf{n}{d}{r}$ implies $\Ekn{k}{n} \subseteq \supp(f+1)$ for all
	$k \in [0,d]$. Hence, if $g(f+1) = 0$, then $g$ must vanish on these slices,
	and thus $g(1 + \thr{d+1}{n}) = 0.$
	Again, by Property~\ref{prop:threshold}, we have
	$$
	\AI(1 + \thr{d+1}{n}) = \min(d+1,n-d)=d+1,
	$$
	and since $d < n/2$, no nonzero Boolean function of degree at most $d$
	can be an annihilator of $1 + \thr{d+1}{n}$, and therefore none can be an
	annihilator of $1+f$.
	This contradicts the existence of such a $g$ with
	$g(f+1) = 0$.

	In both cases we obtain a contradiction. Hence no nonzero $g$ of degree at most
	$d$ can satisfy $g f = 0$ or $g(f+1) = 0$, and we conclude that: $\AI(f) \ge d+1$.

\end{proof}

\begin{proposition}[Upper bound on the algebraic immunity]\label{prop:AIupbound}
	Let $n \in \N^*$ and let $f \in \classf{n}{d}{r}$. Assume that, for all
	$k \in [d+1,n-d-1]$, the function $q_k$ is non-constant on $\Ekn{k}{n}$.
	If there exists $\ell \in \N^*$ such that
	$$
	\log_2\bigl(\max((n-d)/2,\, d+1)\bigr) < \ell \le \log_2(n-d),
	$$
	then $\AI(f) \le 2^\ell + 1$.
\end{proposition}

\begin{proof}
	Let $\ell \in \N$ such that $\ell > \log_2(d+1)$ and consider the $n$-variable Boolean
	function $\psi_{n+1}$ defined by
	$$
	\psi_{n+1}(x)
	=
	\sum_{{i=0 \atop i \equiv n+1 \ (\mathrm{mod}\, 2^\ell)}}^{n} \phikn{i}{n}(x).
	$$
	Since $\ell > \log_2(d+1)$, the function $\psi_{n+1}$ takes the value $0$ on all
	slices of Hamming weight between $n-d$ and $n$ (included).

	For each integer $k$ congruent to $n+1$ modulo $2^\ell$ in the range
	$[d+1,n-d-1]$, we consider the complement of the quadratic function $f_k$
	taken by $f$ on the slice $\Ekn{k}{n}$, namely $1 + f_k$.
	There are $\left\lfloor \frac{n-d}{2^\ell} \right\rfloor + 1$
	integers congruent to $n+1$ modulo $2^\ell$ in the interval $[d+1,n+1]$, hence,
	by the restriction on $\ell$ (and recalling that $\ell > \log_2(d+1)$), exactly $s = \left\lfloor \frac{n-d}{2^\ell} \right\rfloor$
	of them lie in the interval $[d+1,n-d-1]$. We denote by $g_1,\dots,g_s$ the
	quadratic Boolean functions corresponding to the complements of $f_k$ on these
	$s$ slices.

	We now consider the $n$-variable Boolean function $g(x) = \psi_{n+1}(x) \prod_{i=1}^s g_i(x)$.
	We verify that $g$ is an annihilator of $f$ by examining the value of $f g$
	on each slice.

	\begin{itemize}
		\item For $k \in [0,d]$, $f$ takes the value $0$ on all these
		slices, hence $f g = 0$ there.

		\item For $k \in [d+1,n-d-1]$:

		\begin{itemize}
			\item If $k \not\equiv n+1 \ (\mathrm{mod}\, 2^\ell)$, then
			$\psi_{n+1} = 0$ on $\Ekn{k}{n}$, hence $f g = 0$ on this slice.

			\item If $k \equiv n+1 \ (\mathrm{mod}\, 2^\ell)$, then by construction
			$1 + f_k$ is one of the functions $g_i$ in the product defining $g$.
			On this slice, $f$ coincides with $f_k$, and $g$ contains the factor
			$1 + f_k$, so $f g$ takes the value
			$$
			f_k(1 + f_k) \prod_{j\in[1,s]\setminus \{i\}}g_j  = 0.
			$$
		\end{itemize}

		\item For $k \in [n-d,n]$, the function $\psi_{n+1}$ takes the value $0$ on
		all these slices, hence $f g = 0$ there as well.
	\end{itemize}
	Since $f g = 0$ on every slice, we have $f g = 0$ on $\F_2^n$, and thus
	$g$ is an annihilator of $f$.

	There remain two possibilities: either $g$ is the zero function, or it is a
	nonzero Boolean function of degree at most $2s + 2^\ell - 1$, since each $g_i$
	is quadratic and $\psi_{n+1}$ has degree $2^\ell - 1$ by
	Property~\ref{prop:symPeriodic}.

	Now, we consider the case $s = 1$. Then $g$ is the product of $\psi_{n+1}$ with a
	single function $g_m$.
	Since, for all $k \in [d+1,n-d-1]$, the quadratic
	function $q_k$ is non-constant on the slice $\Ekn{k}{n}$, the corresponding
	complement $g_m$ is also non-constant on that slice, and hence
	$g_m \psi_{n+1} \neq 0$.
	Thus $g$ is not the zero function.
	The condition $s = 1$ is equivalent to $\left\lfloor \frac{n-d}{2^\ell} \right\rfloor = 1$,
	that is, $1 \le \frac{n-d}{2^\ell} < 2$.
	Equivalently,
	$$
	\log_2\bigl((n-d)/2\bigr) < \ell \le \log_2(n-d).
	$$
	Under these restrictions, there exists a nonzero annihilator $g$ of degree
	at most $\deg(g) \le 2^\ell + 1$.
	Therefore, $\AI(f) \le 2^\ell + 1$, as claimed.
\end{proof}

We conclude this part by establishing a lower bound on the nonlinearity of the functions in the new class.

\begin{proposition}[Nonlinearity bound]\label{pro:nl}
	Let $n\geq 2$ and $r\in[0,\lfloor n/2\rfloor]$. Then, for all $f\in\classf{n}{d}{r}$, we have
	\(
	\NL(f)
	\geq
	2^{n-1}
	-\frac{n-2d-1}{2}B_{r,n}
	-\sum_{k=0}^{d}\binom{n}{k},
	\)
	where $B_{r,n}$ is defined in Corollary~\ref{cor:nl-all-n}.
\end{proposition}

\begin{proof}[Proof of Proposition~\ref{pro:nl}]
	We start by expressing the Walsh transform of $f$ as a sum of its
	restrictions to the slices. For all $a\in\F_2^n$,
	\(
	\wt{f}(a)=\sum_{k=0}^{n}\wtk{f}{k}(a).
	\)
	We then bound each term in this sum according to the value of $k$.

	\begin{itemize}
		\item
		For $k\in[0,d]\cup[n-d,n]$, we use the trivial bound
		\[
		|\wtk{f}{k}(a)|
		\leq |\Ekn{k}{n}|
		=\binom{n}{k}
		\quad
		\text{for all }a\in\F_2^n.
		\]

		\item
		For $k\in[d+1,\lfloor n/2\rfloor]$, for all $a\in\F_2^n$ we have
		\[
		\wtk{f}{k}(a)
		=
		\sum_{x\in\Ekn{k}{n}}(-1)^{q_k(x)+a\cdot x}
		=
		\sum_{y\in\Ekn{k}{n}}(-1)^{d_{r,n}(y)+b\cdot y+\varepsilon}
		=
		(-1)^\varepsilon\Dtkna{r}{k}{n}{b},
		\]
		for some $b\in\F_2^n$ and $\varepsilon\in\{0,1\}$. Hence, by
		Corollary~\ref{cor:nl-all-n},
		\[
		|\wtk{f}{k}(a)|\leq B_{r,n}.
		\]

		\item
		For $k\in[\lfloor n/2\rfloor+1,n-d-1]$, for all
		$a\in\F_2^n$ we have
		\begin{align*}
		\wtk{f}{k}(a)
		&=
		\sum_{x\in\Ekn{k}{n}}
		(-1)^{1+q_k(P_k(x+1_n))+a\cdot x}\\
		&=
		-\sum_{y\in\Ekn{n-k}{n}}
		(-1)^{q_k(y)+a\cdot P_k^{-1}(y+1_n)}\\
		&=
		-\sum_{y\in\Ekn{n-k}{n}}
		(-1)^{q_k(y)+\w(a)+P_k(a)\cdot y}\\
		&=
		(-1)^{1+\w(a)}
		\sum_{z\in\Ekn{n-k}{n}}
		(-1)^{d_{r,n}(z)+b\cdot z+\varepsilon}\\
		&=
		(-1)^{1+\w(a)+\varepsilon}
		\Dtkna{r}{n-k}{n}{b},
		\end{align*}
		for some $b\in\F_2^n$ and $\varepsilon\in\{0,1\}$. Therefore,
		Corollary~\ref{cor:nl-all-n} gives
		\[
		|\wtk{f}{k}(a)|
		=
		\left|\Dtkna{r}{n-k}{n}{b}\right|
		\leq B_{r,n}.
		\]
	\end{itemize}

	Summing these bounds, we obtain, for all $a\in\F_2^n$,
	\[
	|\wt{f}(a)|
	\leq
	\sum_{k=0}^{d}\binom{n}{k}
	+
	\sum_{k=d+1}^{n-d-1}B_{r,n}
	+
	\sum_{k=n-d}^{n}\binom{n}{k}.
	\]
	Since
	\[
	\sum_{k=d+1}^{n-d-1}1=n-2d-1
	\quad\text{and}\quad
	\sum_{k=n-d}^{n}\binom{n}{k}
	=
	\sum_{k=0}^{d}\binom{n}{k},
	\]
	we obtain
	\[
	|\wt{f}(a)|
	\leq
	(n-2d-1)B_{r,n}
	+
	2\sum_{k=0}^{d}\binom{n}{k}.
	\]

	By definition of the nonlinearity,
	\[
	\NL(f)
	=
	2^{n-1}
	-\frac12\max_{a\in\F_2^n}|\wt{f}(a)|,
	\]
	and therefore
	\[
	\NL(f)
	\geq
	2^{n-1}
	-\frac{n-2d-1}{2}B_{r,n}
	-\sum_{k=0}^{d}\binom{n}{k},
	\]
	which is the desired inequality.

\end{proof}

Functions as defined in Definition~\ref{def:our_function} do not have a
high resilience order (i.e., they do not remain balanced when many input
variables are fixed). A common technique to prevent low-order correlation
biases is to consider the direct sum $g$ of such a function $f$ with a
nonzero linear function of $\ell$ variables.
If $f$ is balanced, so is $g$. Moreover, $\degg(g)=\degg(f)$ when
$\degg(f)\geq 1$, $\AI(g)\geq\AI(f)$, and $\NL(g)=2^{\ell}\NL(f)$,
so that the bias $\varepsilon$ considered in
Section~\ref{subsec:corrAttacks} is the same for $g$ and for
$f$~\cite{EC:MJSC16,DAM:Meaux22}.
The analysis can therefore be carried out on $f$.

\subsection{Determining secure parameters and instance}\label{subsec:param}
To select practical parameters, we implemented a filtered-LFSR estimator tool that estimates security based on each of the attacks described in Section~\ref{sec:cryptanalysis} using the filter's parameters derived from Section~\ref{subsec:newclass} as well as the expected cost of the homomorphic evaluation (following the approach we will describe in Section~\ref{sec:HomomEval}).
The automated selection of parameters for stream ciphers
dedicated to HHE has previously been considered
in~\cite{AFRICACRYPT:GerGinMea24} for the FiLIP cipher.
We estimated security and computation costs for possible parameter sets for $N < 512$, and selected the ones expected to provide the fastest homomorphic evaluation while still achieving at least 128-bit security.
From those, we choose Equation~\ref{eq:main_param} as our main parameter set\footnote{The corresponding functions are balanced, have an AI of at least $25$ and a nonlinearity of at least $2^{98}-2^{78.3}$}
, in particular because $N = 400 = 2^4 \cdot 5^2$ has a reasonable number of divisors which simplifies our code constructions (which will be described in Section~\ref{subsec:code}).
\begin{equation}
	(N, n, d, r) = (400,	99,	24,	31)
	\label{eq:main_param}
\end{equation}

In addition, we use $\ell = 4$ linear taps for variables in direct sum with the weightwise quadratic function.
They do not change the properties used in our analysis, while a linear combination of keystream bits can only be biased if it also cancels the linear taps of every keystream bit it involves; they add no ring multiplication to the homomorphic evaluation (Section~\ref{sec:HomomEval}).

The parameters from Equation~\ref{eq:main_param} establish a large family of possible feedback polynomials, tap positions, linear taps (i.e. taps for the linear part), and quadratic functions that could be used to instantiate the cipher.
We expect any elements from these families to enable secure constructions with respect to generic attacks (Section~\ref{sec:cryptanalysis}), hence we choose elements at random to instantiate the cipher\footnote{We also performed statistical tests to verify the absence of strong structural patterns in the tap positions (\eg, periodicity) and of biased variable occurrences (\eg, a variable never appearing)}.
Let $\mathsf{seed}$ be a public random value, and $\mathbf{r} \gets \textsc{Shake256}(\mathsf{seed})$ be a vector of arbitrary length with elements in $\mathbb{Z}_{2^{16}}$ generated by the Shake256 hash digest of $\mathsf{seed}$, for a given $2^{h-1} < B \leq 2^h$, we define $S_{l,m,B}(x)$ as a rejection-sampling function that returns an ordered set containing the $l$-th subvector of $m$ distinct elements smaller than $B$ in the vector $[\mathbf{x}]_{2^h}$.
We instantiate:

\begin{itemize}
	\item \textbf{Feedback polynomial}: Let $w$ be a generator of $\F_{2^N}^{*}$. Using the randomness derived from the public seed, we sample an exponent $e\in{1,\ldots,2^N-2}$ until $\gcd(e,2^N-1)=1$. We then define
$$
	p(x)=\prod_{i=0}^{N-1}\left(x-w^{e2^i}\right)\in\F_2[x].
$$
	Since $w^e$ is a primitive element of $\F_{2^N}$, $p$ is a primitive  degree-$N$ polynomial.
	\item \textbf{Taps}: $S_{0, n, N}(\mathbf{r})$, \emph{i.e.}, the first $n$ distinct elements smaller than $N$ in $[\mathbf{r}]_{2^h}$, where $2^{h-1} < N \leq 2^h$.
	\item \textbf{Linear taps}: the next $\ell = 4$ distinct elements smaller than $N$ in $[\mathbf{r}]_{2^h}$, \ie continuing the rejection sampling of the taps in the same stream.
	\item \textbf{Quadratic Functions}: Consider the ordered superset $\mathcal{S}_{m,B} = \{T_{i,m,B} \mid T_{i,m,B} = \{(y_j, y_{j+m}) \mid j < m, y = S_{i,2m,B}(\mathbf{r})\}, \bigcap_{i} T_{i,m,B} = \emptyset \}$ (\emph{i.e.}, the rejection-sampling-generated superset of sets of unordered tuples where: no elements repeat within a set; and no tuples repeat across the entire superset), and let $A$ be a vector of the first $(\lfloor n/2 \rfloor - d) = 25$ elements of $\mathcal{S}_{r, n}$:
	\begin{equation*}
		q_k(x) = \sum_{(i,j) \in A_{k - d - 1}} x_{i} x_{j}
	\end{equation*}
	\item \textbf{Permutation}: We take the identity, both for simplicity and to improve performance.
\end{itemize}

In practice, given a public random $\mathsf{seed}$\footnote{Concretely, we take NIST's first random beacon of 2026: $\mathsf{seed}$ = [a5, fd, 82, c3, d2, d3, bd, 40, d8, 28, 41, 6e, 16, 78, 6c, b1, 20, 40, be, 74, 7e, 5, 58, cb, 83, 44, 30, d3, 56, 76, 7, 49, b4, de, 67, 1a, 66, d, 6a, 4f, 16, bb, eb, f1, 21, 9a, 43, 76, c1, 40, 30, f3, d6, a1, 5c, f2, 68, 84, b3, 24, 46, 75, 15, 9c]. Available at \url{https://beacon.nist.gov/beacon/2.0/chain/2/pulse/1595005}}, we generate the following instance:

\begin{itemize}
	\item \textbf{Feedback polynomial in $\F_2[x]$: } exponents in the nonzero terms are
	$400, 399, 398, 396,
	\\
	390, 387, 386, 384, 382, 379, 378, 377, 375, 374, 369, 367, 363, 361, 360, 356, 355, 353,
	\\
	351, 350, 349, 348, 347, 346, 343, 340, 339, 338, 337, 335, 334, 330, 329, 328, 327, 326,
	\\
	325, 323, 321, 318, 315, 314, 313, 312, 311, 309, 306, 304, 303, 299, 298, 295, 294, 293,
	\\
	292, 288, 287, 286, 285, 283, 282, 281, 279, 275, 273, 272, 269, 268, 267, 265, 261, 260,
	\\
	259, 258, 253, 252, 251, 242, 238, 236, 233, 232, 231, 230, 225, 223, 220, 218, 217, 215,
	\\
	214, 213, 209, 208, 204, 202, 201, 200, 197, 192, 187, 185, 179, 175, 174, 173, 172, 169,
	\\ 167,
	166, 164, 160, 158, 155, 154, 153, 151, 149, 144, 143, 142, 140, 139, 138, 137, 136,
	\\
	134, 132, 127, 126, 125, 124, 123, 121, 120, 117, 114, 113, 108, 106, 105, 104, 103, 99,
	\\95, 92, 91, 90, 89, 87, 86, 80, 79, 78, 77, 72, 68, 66, 57, 54, 52, 51, 46, 44, 41, 40, 38, 37, \\
	35, 28, 27, 24, 19, 18, 17, 14, 12, 11, 9, 7, 4, 1, 0$

	\item \textbf{Taps}: $9, 11, 14, 16, 17, 20, 21, 24, 33, 35, 36, 40, 52, 61, 62, 63, 67, 69, 70, 72,
76, 78,
80, \\
82, 89, 91, 96, 101, 107, 108, 111, 115, 123, 127, 130, 134, 141, 145, 149, 150,
153, 157, \\
158, 160, 164, 165, 166, 173, 186, 187, 190, 191, 192, 198, 200, 205, 206, 209, 210,
211,\\
215, 222, 224, 225, 228, 230, 231, 240, 285, 286, 290, 296, 297, 312, 314, 315, 327,
329, \\
334, 337,
339, 340, 343, 349, 354, 356, 362, 364, 366, 367, 369, 373, 378, 379, 388,
390, \\
391, 394, 399.$
	\item \textbf{Linear taps}: $84, 124, 292, 298$.

	\item \textbf{Quadratic Functions}: the $A_0$ to $A_{24}$ are given by

{

$A_{0} = (4,73),(6,62),(7,65),(10,98),(11,29),(13,91),(14,22),(15,35),(16,48),\\
(17,52),(20,37),(21,59),(24,87),(25,76),(30,58),(32,94),(33,93),(34,67),\\
(36,60),(38,61),(39,72),(40,84),(41,77),(45,69),(51,78),(56,83),(63,97),\\
(64,89),(70,96),(71,81),(80,82)
\\
A_{1} = (1,17),(2,80),(5,73),(9,69),(11,47),(13,60),(14,78),(15,24),(16,27),\\
(18,72),(19,38),(20,53),(21,58),(23,89),(28,41),(33,84),(34,39),(35,64),\\
(36,57),(37,71),(40,86),(42,62),(45,97),(51,66),(59,61),(63,81),(70,88),\\
(75,79),(76,77),(87,90),(94,96)
\\
A_{2} = (1,86),(2,50),(3,33),(6,21),(7,27),(10,46),(12,51),(13,76),(14,26),\\
(16,77),(18,40),(22,67),(23,85),(29,62),(30,72),(34,74),(35,65),(39,70),\\
(42,79),(43,82),(47,84),(48,75),(49,60),(52,66),(56,80),(59,78),(63,73),\\
(68,93),(69,89),(71,96),(91,98)
\\
A_{3} = (1,87),(2,59),(4,17),(5,48),(7,39),(8,89),(9,81),(11,50),(13,92),\\
(15,91),(16,21),(19,78),(20,23),(24,97),(25,55),(26,29),(28,57),(30,53),\\
(31,61),(37,43),(38,47),(46,88),(52,74),(56,64),(63,85),(66,94),(69,82),\\
(73,75),(80,83),(86,90),(93,95)\\
A_{4} = (0,5),(1,39),(3,17),(4,65),(6,97),(10,58),(14,27),(16,73),(18,23),\\
(19,45),(21,51),(22,62),(24,61),(25,52),(30,37),(31,81),(32,69),(33,87),\\
(34,40),(36,93),(43,79),(47,98),(54,89),(55,90),(56,92),(57,88),(66,82),\\
(67,84),(68,75),(74,91),(85,95)
\\
A_{5} = (0,55),(4,63),(5,41),(6,81),(7,54),(8,94),(9,93),(11,82),(13,97),\\
(16,43),(19,31),(20,60),(23,95),(24,58),(27,87),(29,40),(30,52),(34,65),\\
(35,70),(38,96),(39,71),(42,67),(47,89),(48,77),(49,66),(51,84),(53,72),\\
(57,78),(62,76),(83,92),(85,91)
\\
A_{6} = (0,30),(1,98),(3,8),(4,87),(6,10),(11,36),(15,60),(17,48),(18,53),\\
(21,73),(22,80),(27,85),(28,29),(31,75),(32,62),(33,49),(34,41),(37,66),\\
(38,91),(42,78),(45,63),(50,70),(56,57),(58,72),(59,64),(61,88),(67,89),\\
(68,71),(76,92),(83,93),(95,97)
\\
A_{7} = (0,43),(2,34),(3,15),(4,77),(5,37),(6,14),(7,96),(8,22),(10,52),\\
(11,69),(19,53),(20,38),(24,85),(25,66),(26,39),(27,40),(28,45),(29,64),\\
(30,62),(32,88),(35,41),(49,50),(55,80),(56,97),(61,90),(63,92),(65,89),\\
(67,76),(75,86),(79,91),(84,95)
\\
A_{8} = (0,65),(1,91),(3,64),(6,36),(15,31),(16,97),(17,27),(18,93),(21,84),\\
(24,75),(25,56),(30,76),(32,50),(35,59),(37,95),(39,46),(40,66),(42,83),\\
(43,96),(44,74),(45,72),(48,69),(49,92),(51,54),(52,57),(55,94),(58,85),\\
(60,63),(71,98),(79,82),(80,89)
\\
A_{9} = (3,87),(4,92),(6,26),(9,84),(11,73),(12,59),(16,65),(18,39),(19,41),\\
(20,40),(21,43),(25,86),(29,47),(30,60),(34,89),(37,97),(38,77),(42,55),\\
(44,51),(48,72),(49,69),(50,95),(52,88),(54,62),(57,81),(58,64),(63,75),\\
(76,83),(78,98),(79,93),(82,85)
\\
A_{10} = (0,29),(1,61),(4,60),(7,25),(8,12),(13,23),(15,64),(17,69),(18,47),\\
(21,33),(22,54),(24,36),(28,58),(30,34),(31,88),(32,66),(38,89),(39,77),\\
(40,83),(41,84),(42,82),(43,65),(45,71),(46,85),(50,74),(55,97),(63,72),\\
(67,75),(68,92),(73,80),(91,96)
\\
A_{11} = (0,69),(1,94),(4,47),(5,65),(6,7),(8,18),(9,90),(12,84),(14,55),\\
(19,20),(23,60),(29,37),(30,40),(32,68),(33,76),(34,86),(35,96),(38,41),\\
(44,80),(45,88),(46,78),(48,98),(49,57),(50,52),(51,91),(54,75),(58,97),\\
(59,71),(63,87),(67,79),(77,95)
\\
A_{12} = (0,39),(1,32),(2,42),(3,28),(5,68),(7,38),(8,69),(9,35),(12,30),\\
(14,65),(16,80),(19,79),(20,67),(21,40),(22,88),(23,44),(24,91),(25,72),\\
(31,84),(33,60),(34,54),(36,97),(37,74),(47,92),(48,90),(49,78),(51,57),\\
(55,93),(64,71),(75,96),(77,86)
\\
A_{13} = (0,48),(2,30),(4,33),(5,11),(6,47),(8,63),(12,27),(13,84),(16,20),\\
(17,31),(18,85),(19,73),(21,95),(22,78),(24,80),(25,62),(29,90),(35,71),\\
(36,70),(37,69),(42,64),(45,92),(49,86),(54,93),(58,61),(60,68),(67,96),\\
(72,88),(76,81),(79,94),(83,98)
\\
A_{14} = (1,13),(2,71),(3,44),(4,50),(5,19),(6,18),(7,91),(9,30),(10,12),\\
(11,45),(16,82),(17,46),(20,66),(22,87),(23,74),(26,86),(27,75),(29,65),\\
(35,67),(36,94),(37,39),(38,69),(40,93),(42,95),(51,70),(52,68),(55,89),\\
(60,76),(62,80),(72,78),(90,96)
\\
A_{15}= (0,15),(1,10),(5,49),(6,52),(8,31),(9,25),(11,92),(12,44),(13,19),\\
(16,40),(17,72),(20,39),(22,74),(29,59),(30,65),(33,35),(36,69),(38,58),\\
(43,47),(46,50),(48,63),(51,89),(55,57),(60,98),(62,67),(66,75),(68,88),\\
(73,86),(78,91),(85,94),(96,97),\\
A_{16} = (0,88),(1,44),(3,36),(5,82),(6,50),(11,33),(13,58),(15,25),(17,57),\\
(18,79),(19,80),(20,73),(21,48),(22,64),(24,90),(26,49),(27,77),(28,93),\\
(30,32),(34,35),(38,81),(39,53),(40,65),(43,55),(47,85),(54,76),(56,72),\\
(70,91),(83,96),(92,97),(94,98)
\\
A_{17} = (1,82),(2,83),(5,86),(6,78),(8,79),(9,46),(11,93),(12,70),(13,53),\\
(15,73),(17,54),(18,69),(19,85),(21,47),(23,55),(24,51),(25,39),(26,62),\\
(33,71),(36,42),(37,61),(40,75),(43,98),(48,80),(49,96),(50,97),(58,89),\\
(59,65),(60,87),(76,95),(91,94)
\\
A_{18} = (2,65),(3,96),(4,49),(6,23),(7,56),(8,55),(9,94),(10,35),(11,34),\\
(12,62),(14,80),(16,72),(17,21),(18,89),(22,61),(27,98),(31,74),(32,75),\\
(33,85),(38,73),(39,86),(40,51),(41,92),(45,82),(47,79),(48,53),(52,83),\\
(58,76),(70,97),(81,95),(90,93)
\\
A_{19} = (1,37),(2,23),(4,13),(5,96),(8,43),(9,60),(11,68),(12,69),(14,25),\\
(15,83),(17,49),(18,80),(19,58),(20,92),(24,64),(30,48),(32,79),(33,40),\\
(35,77),(36,74),(42,45),(47,65),(52,53),(54,95),(56,71),(63,89),(67,85),\\
(70,73),(72,84),(75,98),(78,82)
\\
A_{20} = (2,84),(3,12),(4,98),(5,71),(6,93),(9,59),(10,53),(13,46),(14,16),\\
(18,82),(20,27),(21,54),(24,33),(25,81),(26,70),(28,94),(29,89),(31,35),\\
(32,90),(37,52),(39,57),(40,96),(41,64),(43,76),(49,83),(50,63),(51,72),\\
(58,69),(60,92),(62,86),(65,67)
\\
A_{21} = (0,20),(1,26),(2,68),(3,50),(4,5),(7,47),(9,71),(10,32),(11,91),\\
(13,52),(14,30),(15,40),(17,22),(18,92),(24,89),(25,78),(27,79),(28,31),\\
(34,80),(36,44),(37,94),(38,45),(39,90),(46,98),(48,82),(57,59),(61,66),\\
(63,69),(64,65),(67,95),(74,84)
\\
A_{22} = (0,22),(1,52),(2,32),(4,11),(5,40),(8,28),(9,58),(10,56),(12,71),\\
(13,96),(16,67),(19,97),(20,55),(25,43),(27,91),(34,63),(36,92),(37,83),\\
(41,73),(42,47),(44,77),(45,59),(46,68),(48,74),(51,76),(54,87),(57,84),\\
(60,82),(64,79),(69,80),(78,90)
\\
A_{23} = (0,27),(1,11),(2,18),(5,57),(6,33),(9,91),(10,36),(15,90),(19,75),\\
(20,89),(21,86),(23,37),(24,62),(25,68),(26,58),(30,78),(31,60),(32,63),\\
(34,38),(35,48),(40,50),(51,92),(53,88),(56,96),(61,94),(66,95),(70,71),\\
(77,93),(81,83),(82,98),(87,97)
\\
A_{24} = (2,75),(5,43),(9,44),(10,61),(11,88),(12,73),(13,81),(14,76),(15,72),\\
(16,57),(17,40),(18,29),(20,22),(23,84),(25,42),(26,47),(30,94),(33,80),\\
(37,48),(41,51),(46,82),(49,79),(50,85),(52,93),(54,59),(55,91),(56,67),\\
(63,78),(64,96),(65,77),(83,90).
$
	}%
\end{itemize}

\section{Evaluating the LFSR homomorphically}\label{sec:problemSt}

In the classical evaluation of an LFSR, the full state is updated at each clock cycle. Under homomorphic encryption, this translates to performing a limited number of homomorphic additions per keystream bit, with the count determined by the number of non-zero coefficients in the LFSR feedback polynomial.
However, accumulating these additions across successive cycles results in ciphertext noise that scales with the total number of generated keystream bits, ultimately yielding excessive noise levels that hinder the homomorphic evaluation of the filtering function.

One way to avoid the noise blow-up is to rely on the property that any element of the state at any point can be expressed as a linear combination of the initial state:
\[s_i(t)=\alpha_1 k_1 +\cdots +\alpha_N k_N,\]
where the coefficients $\alpha_i$ are publicly derived from $i$ and the LFSR polynomial.
Using this linear combination, any ciphertext corresponding to an LFSR state element can be computed from the $N$ ciphertexts of the initial state (the key in our context),
by summing at most $N$ elements, namely those such that $\alpha_i=1$

In the evaluation of Nostalgia~\cite{TOSC:CGMMP25} for example, the sum constitutes a significant part of the transciphering latency.
In this part, we look at solutions to perform fewer sums by using more initial ciphertexts.

As a motivating example, Suppose the server has access as before to an encryption of each $k_i$ individually and additionally one ciphertext E of the sum $\sum_{i=1}^N k_i$.
Then, for a linear combination where more than $N/2$ coefficients $\alpha_i$ are equal to one, the state element is computed as the sum of $E$ and the $d<N/2$ ciphertexts such that $\alpha_i=0$.
For a linear combination with at most $N/2$ nonzero coefficients, the corresponding ciphertexts are summed.
With this strategy, any element of the LFSR state can be computed with at most $N/2$ elements in the sum rather than $N$ in the original case. The average number of elements per sum is also reduced.

The additional ciphertext $E$ can be computed by the server itself before the transciphering, which corresponds to a setup phase,
and can be treated as an offline computation.
Alternatively, the client may compute the corresponding linear combination and encrypt the result homomorphically. This corresponds to sending one additional fresh ciphertext to the server, as for the key bits.
In this case, instead of sending $N$ ciphertexts in the setup phase of the HHE, the client sends $m=N+1$ fresh ciphertexts.
The advantage of this method is that the error parameters for all the ciphertexts of the state can be upper bounded by $N/2$ times the error of a fresh ciphertext.
This provides a trade-off between the speed of the transciphering and the quantity of encrypted key material the client has to send.

In practice, we consider trade-offs with
 $m\le2^{20}$. These techniques that decrease the online timing of the transciphering by increasing the key material
 apply to HHE schemes using LFSRs. They could be used to speed up the timings of Nostalgia~\cite{TOSC:CGMMP25} or Transistor~\cite{C:BBB+25}.

Assume $m$ is the number of fresh ciphertexts the client has to send to the server and $t$ is the maximum number
of fresh ciphertexts needed to generate a new ciphertext.
In Section~\ref{subsec:code}, we analyze the trade-offs between the parameters $(m,t)$ from an error-correcting codes perspective.
Section~\ref{subsec:codes} describes how to reconstruct any LFSR state using short covering codes, and Section~\ref{subsec:trade-off} provides concrete $(m,t)$ parameter choices for transciphering in Simplicity.

\subsection{Error-correcting code approach}\label{subsec:code}

\begin{problem}[Bounded Sparsity]
	Let $\n,\rho\in\mathbb{N}$. The problem of \textit{bounded sparsity} is to seek a set $S$ of $\ell$ elements in $\mathbb{F}_2^\n$ such that every element
	$v\in\mathbb{F}_2^\n$ can be written as the sum of at most $\rho$
	elements of $S$.
\end{problem}
Recall from coding theory that a $k$-dimensional linear subspace in $\F_2^\ell$ is called a binary linear code of length $\ell$ and co-dimension $\n=\ell -k$,
which can be defined from a $\n \times \ell$ parity-check matrix $H$ as $\{x\in\mathbb{F}_2^\ell : xH^{\intercal}=0\}$, where $H^{\intercal}$ denotes the transpose of $H$.

For a binary linear code $C$ of length $\ell$, its covering radius~\cite{Cohen_1985} is defined as
\begin{equation}\label{Eq-CR}
\rho(C) := \max \{\min \{\hd(x,c): c \in C\}, x \in \F_2^\ell\},
\end{equation} where $\hd(x,c)$ is the Hamming distance between $x$ and $c$.
Problem 1 is closely related to the covering radius of binary linear codes.
\begin{lemma}[Reduction to covering radius]\label{lem:reduction} For a set $S $ of $\ell$ elements in $\F_2^\n$,
	place its elements as the columns of an $\n \times \ell $ matrix over $\mathbb{F}_2$, denoted by $H$,
	and define a linear code $C=\{x\in\mathbb{F}_2^\ell : xH^{\intercal}=0\}$. The following are equivalent:
	\begin{enumerate}
		\item\label{it:xor} Every $v\in\mathbb{F}_2^\n$ can be written as the sum of at most $\rho$ rows of $H^{\intercal}$.
		\item\label{it:covering} The code $C$ has length $\ell$, co-dimension $\n$ and covering radius $\rho$.
	\end{enumerate}
\end{lemma}

\begin{proof}
	The $\ell\times \n$ matrix $H^{\intercal}$ induces a linear transformation $\varphi$ from $\F_2^\ell$ to $\F_2^\n$ given by $\varphi(x)=xH^{\intercal}$.
	We see that any $v=\varphi(x)$ can be expressed as a sum of rows of $H$ that are indexed by nonzero entries in $x\in \F_2^\ell$.

	\emph{(\ref{it:xor}$\Rightarrow$\ref{it:covering})} Any $v\in \F_2^\n$ can be written as $v=xH^{\intercal}$ for a certain
	$x\in \F_2^\ell$ with Hamming weight at most $\rho$. Thus the linear transformation $\varphi$ is surjective, equivalently, the code  $C$ defined by $H$ has co-dimension $\n$.
	With respect to $C$, the vector space $\F_2^\ell$ is partitioned into $2^{\ell-\n}$ cosets, i.e., $\F_2^\ell = (y_1+C)\sqcup (y_2+C)\sqcup \cdots \sqcup (y_{2^{\ell-\n}}+C)$, where $y_j+C  =\{y_j +c : c \in C\}$ for $j=1,2,\dots,2^{\ell-\n}$ and $y_j$
	is the coset leader, which has the smallest Hamming weight among all elements in $y_j+C$. Then for each element $x\in y_j+C$, one has  $\min\{\hd(x,c):c\in C\} =\min\{\w(y_j+c):c\in C\}=\w(y_j)$.
	Under the linear transformation $\varphi$, the preimage of each $v\in \F_2^\n$ is a coset $y_j+C$, indicating $v=y_jH^\intercal$. That is to say, $v$ can be represented by a sum of rows of $H^\intercal$ indexed by nonzero entries of $y_j$.
	The statement \ref{it:xor} implies that the maximum Hamming weight of all coset leaders $y_1, y_2, \dots, y_{2^{\ell-\n}}$ is at most $\rho$.
	This determines the covering radius of $C$ as below
	\[
	\max \{\{\min \hd(x,c): c\in C\}: x\in \F_2^\ell \} = \max\{\w(y_j): j=1,2,\dots, 2^{\ell-\n}
	\} 	 =\rho.
	\]

	\emph{(\ref{it:covering}$\Rightarrow$\ref{it:xor})} When $C$ has co-dimension $n$ and covering radius $\rho$,
	the value $\min\{\hd(x,c): c\in C\}$ for certain $x\in \F_2^\ell$ is equal to the Hamming weight of a coset leader $y$ of a coset containing $x$; furthermore,
	the covering radius $\rho(C)=\max \{\{\min \hd(x,c): c\in C\}: x\in \F_2^\ell \}$ corresponds to the maximum Hamming weight of all the coset leaders $y_1,y_2,\dots, y_{2^{\ell-\n}}$.
	For any $v\in \F_2^\n$, there exists a unique coset $y+C$ such that $v=xH^{\intercal}$ for any $x\in y+C$.
	Consequently, it can be represented by a sum of rows in $H^{\intercal}$ indexed by the nonzero entries in $y$,
	which has Hamming weight at most $\rho$.
\end{proof}

The problem of bounded sparsity reduces to the problem of finding a binary linear code of short length $\ell$ and co-dimension $\n$ with covering radius $\rho$.
Denote by $\ell(\n,\rho)$ the smallest length $\ell$ of binary codes for given co-dimension $\n$ and covering radius $\rho$.
The following lemma recalls some known results on the length function $\ell(\n,\rho)$.

\begin{lemma}\cite{Brualdi_1989} \label{lem_len_func}
	Let $\n$ and $\rho$ be positive integers with $\n>\rho$. Then the following statements hold:
	\begin{itemize}
		\item $ \ell(\n,\rho) \geq \min\{\ell: \sum_{i=0}^\rho {\ell\choose i} \geq 2^\n\} $ (the sphere packing bound);
		\item $\ell(\n,\rho)\leq 2^\n-1$ with equality if and only if $\rho=1$ (the Hamming codes);
		\item $\ell(\n,\rho+1)\leq \ell(\n,\rho)$;
		\item $\ell(\n,\rho) < \ell(\n+1,\rho)$.
	\end{itemize}
\end{lemma}
Given parameters $\n,\rho$ with $\n>\rho$, it is rather challenging to determine $\ell(\n,\rho)$ and construct codes of length $\ell(\n,\rho)$~\cite{Brualdi_1989}.
In the sequel we discuss the approach to generating binary seed codes with short lengths (as close to $\ell(\n,\rho)$ as possible), for given parameters $\n$ and $\rho$.
For brevity, we use $[\ell, \n;\rho]$ to denote a binary linear code with length $\ell$, co-dimension $\n$ and covering radius $\rho$.

\smallskip

\noindent\textbf{Short Seed Codes.}  Codes that reach the sphere covering bound ${\ell\choose 0} + \cdots +{\ell\choose \rho} = 2^\n$, are the shortest codes for given $\n$ and $\rho$,
and they are known as \textit{perfect codes}. Nevertheless, there exist only a few families of perfect codes.
Binary perfect codes are restricted to repetition codes, the binary Hamming codes and the binary Golay code.
We recall the parity-check matrix of some short codes of these families below, which will be used as seed codes in later constructions:
\begin{itemize}
	\item $[3,2;1]$ repetition code: $	H=\begin{bmatrix}
	011 \\ 101
	\end{bmatrix}$

	\item  $[7,3;1]$ Hamming code:
	\[
	H=\begin{bmatrix}
	0001111 \\ 0110011 \\ 1010101
	\end{bmatrix}
	\] For $[2^\n-1,\n; 1]$ Hamming code, the columns correspond to nonzero integers $1,2,\dots, 2^\n - 1$.
\end{itemize}

\noindent\textbf{Iterative Constructions.}
Several methods were introduced to construct codes with good parameters in the literature~\cite{GrahamSloane1985,Cohen_1985,Brualdi_1989}.
Below we recall two simple but effective methods: the \textit{direct sum (DS)} and \textit{amalgamated direct sum (ADS)} methods.
For $i=1,2$, let $C_i$ be a binary linear code with parameters $(\ell_i, \n_i, \rho_i)$. Then the direct sum of $C_1$ and $C_2$ defined by
$
C_1\oplus C_2 = \{(c_1,c_2): c_1 \in C_1, c_2\in C_2\}
$
has parameters $(\ell_1+\ell_2, \n_1+\n_2, \rho_1+\rho_2)$.
Denote by $H_i$ the parity-check matrix of $C_i$ for $i=1$ and $2$.
The parity-check matrix $H$ of the DS of $C_1$ and $C_2$
is given as below (the left one):
\[
H=
\left[\begin{array}{c|c}
H_1 & 0 \\
\hline 0  &  H_2
\end{array}\right], \quad
\widetilde{H} =
\left[\begin{array}{cc}
H_1 &  \vline \hspace{6pt} 0 \\
\hline 0  \hspace{6pt}  \vline  &  H_2
\end{array}\right].
\]
Consider the matrix $\widetilde{H}$ constructed as above,
where $H_1$ and $H_2$ ``overlap'' in one column. The code $C$ that allows $\widetilde{H}$ as a parity-check matrix is called the ADS of $C_1$ and $C_2$, denoted by $C_1 \dotoplus C_2$.
It was shown~\cite[Sec.~II]{GrahamSloane1985} that
if $C_1$ and $C_2$ are \textit{normal}, then the overlapping column of $H_1$ and $H_2$ can be chosen such that the ADS of $C_1$ and $C_2$
has parameters $(\ell_1+\ell_2-1, \n_1+\n_2, \leq \rho_1+\rho_2)$.

For a given co-dimension $\n$, the $[2^\n-1,\n;1]$ Hamming code is perfect and normal.
By applying the ADS method on two binary Hamming codes, one can obtain
a $[2^{\n_1}+2^{\n_2}-3, \n_1+\n_2; 2]$ linear code, which is shorter than many codes with covering radius $2$.
In this way, the code length can be as short as below:
\[
\ell = \begin{cases}
3\cdot 2^{\frac{\n-1}{2}} - 3,&\text{ if  $\n$ is odd}, \\
2\cdot 2^{\frac{\n}{2}} - 3,&\text{ if  $\n$ is even}.
\end{cases}
\]
Furthermore, for a given co-dimension $\n \geq 7$, a generic method as described in~\cite{GDT1991}
can yield $[\ell, \n; 2]$ codes with  even shorter length
\[
\ell = \begin{cases}
5\cdot 2^{\frac{\n-1}{2}-1} - 1,& \text{ if $\n$ is odd},\\
7\cdot 2^{\frac{\n}{2}-2} - 1,&\text{ if  $\n$ is even}. \\
\end{cases}
\]

The parity-check matrices are constructed from smaller block matrices. Precisely, for odd $\n = 2\n_1-1$,
the parity-check matrix has the form $H^{(2\n_1-1)}=\begin{bmatrix}
N & D & Q & M & G
\end{bmatrix}$ with
\[
\begin{array}{c}
N = \begin{bmatrix}
0 \cdots 0 \\ \hline
E_0^{\n_1-2} \\
P^{\n_1}(e_0) \\
\end{bmatrix},
D=\left[\begin{array}{c}
1 \cdots 1 \\ \hline
{F^{2(\n_1-2)}\left(w_1\right)} \\
\hline \begin{array}{l}
0 \cdots 0 \\
0 \cdots 0
\end{array}
\end{array}\right],
Q=\left[\begin{array}{c}
1 \cdots 1 \\ \hline
{F^{2(\n_1-2)}\left(w_2\right)} \\
\hline 0 \cdots 0 \\
1 \cdots 1
\end{array}\right], \\
M=\left[\begin{array}{c}
1 \cdots 1 \\ \hline
{F^{2(\n_1-2)}\left(w_3\right)} \\
\hline 1 \cdots 1 \\
0 \cdots 0
\end{array}\right],
G=\left[\begin{array}{c}
1 \cdots 1 \\ \hline {P^{\n_1-2}\left(e_0\right)} \\
E^{\n_1-2} \\ \hline {1 \cdots 1} \\
1 \cdots 1
\end{array}\right],
\end{array}
\] where $w_1, w_2, w_2$ are pairwise different elements in $\F_2^{\n_1-2}$ and matrices $E_0^{\n_1-2}$, $P^{\n_1}(e_0)$, $F^{2(\n_1-2)}(a)$ and $E^{\n_1-2}$ are matrices as described in~\cite[Sec.~II]{GDT1991};
and for even $\n = 2\n_1$, the parity-check matrix is of the form $H^{(2\n_1)}=\begin{bmatrix}
Z & Y
\end{bmatrix}$ where
\[
Z= \begin{bmatrix}
0\cdots 0 \\  \hline
B
\end{bmatrix}, Y=\left[\begin{array}{c}
1 \cdots 1 \\ \hline {E^{\n_1-1}} \\
P^\n_1\left(e_0\right)
\end{array}\right]
\] with $B$ derived from $H^{(2\n_1-1)}$ by removing the column $[10\dots 0]^\intercal$. For example,  one can derive parity-check matrices for $\n=7$ and $\n=8$, respectively, as follows:
\[
H^{(7)} =
\left[\begin{array}{lllll}
000 & 1111 & 1111 & 1111 & 1111 \\
\hline 011 & 0011 & 0011 & 0011 & 0000 \\
101 & 0101 & 0101 & 0101 & 0000 \\
000 & 0011 & 0101 & 0110 & 0011 \\
000 & 0110 & 0011 & 0101 & 0101 \\
000 & 0000 & 0000 & 1111 & 1111 \\
000 & 0000 & 1111 & 0000 & 1111
\end{array}\right], \,\,
H^{(8)} = \left[\begin{array}{ccc}
000 & 000000000000000 & 11111111 \\
\hline 000 & 111111111111111 & 00001111 \\
011 & 011001100110000 & 00110011 \\
101 & 101010101010000 & 01010101 \\
000 & 011010101100011 & 11111111 \\
000 & 110001101010101 & 11111111 \\
000 & 0000000111111111 & 00000000 \\
000 & 000111100001111 & 00000000
\end{array}\right]
\]

\begin{table}[ht]
	\caption{Comparison of the lengths $\ell$ of known short codes for given co-dimensions $\n$}\label{tab:code_lengths}
	\[
	\begin{array}{|c|cccccccccccc|}
	\hline
	\n &  7& 8 & 9 &  10 & 11 & 12 &  13 & 14 & 15 & 16 & 17  & 18
	\\ \hline
	\ell(\text{ADS})
	&21&29&45&61&93&125&189&253&381&509&765&1021
	\\
	\ell(\text{\cite{GDT1991}})
	&19 &27 &39 &55 &79 &111 &159 &223 &319 &447 &639 &895 \\
	\ell(\text{\cite{davydov2025newupperboundsbinary}})
	&19 &26 &39 &53 &79 &107 &159 &215 &319 &431 &639 &831  \\ \hline \hline
	\n & 19 & 20 & 21 & 22  & 23 & 24 & 25 & 26 & 27 & 28 & 29 & 30
	\\ \hline
	\ell(\text{ADS})
	&1533 &2045 &3069 &4093 &6141 &8189 &12285 &16381 &24573 &32765 &49149 &65533 \\
	\ell(\text{\cite{GDT1991}})
	&1279 &1791 &2559 &3583 &5119 &7167 &10239 &14335 &20479 &28671 &40959 &57343
	\\
	\ell(\text{\cite{davydov2025newupperboundsbinary}})
	&1279 &1663 &2559 &3389 &5119 &6781 &10239 &13565 &20479 &26623 &40959 &53247 \\
	\hline
	\end{array}
	\]
\end{table}

It is worth noting that very recently Davydov, Marcugini and Pambianco in~\cite{davydov2025newupperboundsbinary}
further shortened the code length $\ell(\n,2)$ for even $\n$ to
\[
\ell = \begin{cases}
26.5\cdot 2^{\frac{\n}{2}-4} - 3 & \text{ for } 8\leq \n \leq 26, \n \neq 18, 20 \\
26\cdot 2^{\frac{\n}{2}-4} - 1 & \text{ for } \n = 18, 20 \text{ and } \n \geq 28.
\end{cases}
\]
The constructions in \cite{davydov2025newupperboundsbinary} involve more complicated notations and methods and are beyond the scope of the context in this work.
We do not explain the constructions here. Table~\ref{tab:code_lengths} compares the code lengths $\ell$ obtained from the existing constructions for $\n$ ranging from $7$ up to $30$.

\subsection{Reconstructing LFSR states from short covering codes}\label{subsec:codes}

Below we reconstruct any LFSR state from a set of $m$ states by applying direct sum on short covering codes.

For an LFSR state $ (s_1,\dots, s_N)\in \F_2^N$, choose an integer $\n$ that divides $N$ and partition it into $N/\n$ chunks with each having length $\n$.
These $N/\n$ chunks of the state will be treated independently by employing a same $[\ell, \n;2] $ binary linear code $C$ with parity-check matrix $H$.
The covering radius of $C$ implies that \[
\F_2^{\n} = \{H^\intercal\} \cup \{h_1 + h_2:\, h_1, h_2 \in \{H^\intercal\} \},
\]
where $\{H^\intercal\}$ denotes the set of all rows in $\{H^\intercal\}$.
That is to say, each chunk is a binary vector in $\F_2^\n$ and it is either a row of $H^\intercal$ directly or a sum of two rows in $H^\intercal$.
Consequently, by using the following $\frac{\ell}{\n}N \times N$ matrix
\[M=
\begin{bmatrix}
H^\intercal & & &  \\
& H^\intercal & &  \\
& & \ddots & \\
& & & H^\intercal
\end{bmatrix},
\]
one can express the LFSR state $ (s_1,\dots, s_N)$ as a sum of at most $2N/\n$ rows of $M$.

In the above reconstruction process, given a binary $\n$-tuple in a chunk, one needs the index or two indices of rows in $H^\intercal$ to reconstruct the tuple.
The derivation of indices depends on the specific construction method of $H$. When the ADS method is used, the matrix $H$ can be chosen in a way such
that the overlapped column in $H$ for the two parity-check matrices $H_1, H_2$ of Hamming codes is the all-one column. In this way, we can easily generate the index or two indices of columns in $H$ from which
the input $\n$-tuple can be reconstructed. Alternatively, when the method in \cite{DDL1994} is employed to generate shorter codes, generating column indices for an input $\n$-tuple on the fly becomes much more complicated.
Under such a circumstance, we can pre-compute a look-up table for each $\n$-tuple and its corresponding index or indices. The look-up table comes with additional storage cost but can instantly give the summands for any
input $\n$-tuple.

Based on the above analysis, we have the following proposition.
\begin{proposition}[Reconstruction]\label{propo:code:reconstruct}
	Let $C$ be an  $[\ell, \n;2]$ binary linear code with a parity-check matrix $H$, where $\n$ is a divisor of $N$.  Let $S$ be the set of $m = \frac{\ell}{\n}N$ rows of the matrix $M$ as above.
	Then any nonzero state in a binary LFSR of length $N$ is a sum of at most $t=2N/\n$ states from $S$.

	Furthermore,
	denote by $\Lambda_k$ the number of states in $\F_2^N$ that require exactly $k$ states from $S$ for $k=0,1,\dots, t$, then
	\[
	\Lambda_k = \sum_{\substack{i+2j = k \\i,j\geq 0}} {t/2 \choose i} {t/2 - i \choose j} \ell^i (2^\n - 1 - \ell)^{j}.
	\]
\end{proposition}
\begin{proof}[Proof of Proposition~\ref{propo:code:reconstruct}]
	Any state of length $N$ can be deemed as a concatenation of $N/\n$ blocks of length $\n$.
	Since the linear code $C$ has covering radius $2$, any block vector $v \in \F_2^{\n}$ is a sum of at most two rows of $H^{\intercal}$.
	For convenience, here we assume the zero vector is derived from zero row in the matrix $H^{\intercal}$.
	According to the direct sum approach, any state of length $N$ can be expressed as a sum of at most $2 * N/\n$ rows from $M$. The first part of the statement thus follows.

	Furthermore, suppose a state of length $N$ is a sum of $k$ elements in $S$ with $0\leq k \leq t$.
	We divide this state into $N/\n=t/2$ blocks, among which there might be $i$ blocks corresponding to one row in $H^{\intercal}$ and $j$ blocks corresponding to a sum of two rows in $H^{\intercal}$.
	These blocks, together with all-zero vectors of length $\n$, can form the state provided that $i + 2j = k$. Consequently, we have
	\[
	\Lambda_k = \sum_{\substack{i+2j = k \\i,j\geq 0}} {t/2 \choose i} {t/2 - i \choose j} \ell^i (2^\n - 1 - \ell)^{j}.
	\] The desired statement thus follows.
\end{proof}

A routine calculation shows that $\Lambda_k$ is the coefficient of $x^k$ in the polynomial $(1+\ell x + (2^\n-1-\ell)x^2)^{t/2}$,
 which implies $\sum_{k=0}^{t}\Lambda_k  = 2^{t\n/2} = 2^N$ when setting $x=1$. Furthermore,
the expected number of summand states needed to reconstruct a binary state of length $N$ is given by
\[
\sum_{k=0}^{t} k\frac{  \Lambda_k}{2^N} =\frac{1}{2^N}\sum_{k=0}^{t} k\sum_{\substack{i+2j = k \\i,j\geq 0}} {t/2 \choose i} {t/2 - i \choose j} \ell^i (2^\n - 1 - \ell)^{j}.
\]

\subsection{Concrete Parameters Selection}\label{subsec:trade-off}

As explained in Section~\ref{subsec:param}, we choose $(N,n,d,r)=(400,99,24,31)$ as our main secure parameter set.
Since $N=400=2^4\cdot5^2$, we consider divisors $\n\mid N$ as chunk sizes in the reconstruction process, yielding different trade-offs between the number $m=\frac{\ell}{\n}N$ of stored ciphertexts and the number of fresh ciphertexts required for reconstruction.
Table~\ref{tab:code_parameters} reports $m$, together with the maximum and expected numbers $t$ and $k$, respectively, of fresh ciphertexts required to reconstruct one LFSR state bit.

For $\n=2$, we use the $[3,2;1]$ repetition code of Section~\ref{subsec:code}; its covering radius is $1$, giving $t=N/\n=200$ and $k=3N/(4\n)=150$.
For the even co-dimensions $\n\in \{8,10,16,20\}$, we use the construction of Gabidulin, Davydov and Tombak~\cite{GDT1991}, which yields $[\ell,\n;2]$ codes of length $\ell=7\cdot2^{\n/2-2}-2$, and our implementation uses the instances $\n=8$ and $\n=16$.
For $\n=25$, we use the odd co-dimension construction from the same work, of length $\ell=5\cdot2^{(\n-1)/2-1}-1=10239$.
In our implementation, \textsc{CODE.Reconstruct} uses a precomputed lookup table mapping each syndrome to a coset leader of weight at most the covering radius; the reconstruction procedure and its implementation are detailed in Section~\ref{subsec:lfsrStep}.
Shorter codes are known for some of these co-dimensions, for instance
$\ell(16,2)\leq431$~\cite{DDL1994} and $\ell(20,2)\leq1663$~\cite{davydov2025newupperboundsbinary} (see Table~\ref{tab:code_lengths}); they could therefore replace ours as drop-in components, reducing $m$ by $3.4\%$ and $7.1\%$, respectively, without changing $t$.

\begin{table}[ht]
	\caption{Practical code parameters.}
	\label{tab:code_parameters}
	\centering
	\begin{tabular}{|c|cccccc|}
	\hline
	$\n$ & 2 &  8 & 10 & 16 & 20 & 25  \\ \hline
	$\ell$ & 3 & 26 & 54 & 446 & 1790 & 10239 \\
	\hline \hline
	$m$ & 600 & 1300& 2160& 11150& 35800 & 163824 \\ \hline
	$t$ & 200 & 100 & 80 &  50 &  40& 32 \\
	\hline
    $k$ & 150 & 94.53 & 77.85 &  49.83 &  39.96& 31.99 \\
	 \hline
	\end{tabular}
\end{table}

\section{Homomorphic evaluation}\label{sec:HomomEval}

We take Nostalgia~\cite{TOSC:CGMMP25}'s approach as a starting point for our homomorphic evaluation. Similar to them, we build a GSW-based~\cite{C:GenSahWat13} approach using leveled-TFHE techniques~\cite{DBLP:journals/iacr/ChillottiGGI17} with separate levels for LFSR Step and Filter Function. Compared to them:
\begin{itemize}
	\item We provide an \textbf{optional setup-phase}, which extracts the initial LFSR state from a compact representation, enabling us to have keys that are up to 22 times smaller than Nostalgia.
	\item We introduce the \textbf{code-based reconstruction} from Section~\ref{sec:problemSt} for the LFSR state, which enables us to reduce the number of GSW internal products by a factor of 10 compared to Nostalgia's LFSR update.
	\item We exploit the symmetry and structure of our \textbf{new filter function} to optimize the filter function evaluation. Concretely, we evaluate all $n + 1 = 100$ possible functions $f_k$ with just $\lfloor n/2 - d \rfloor = 25$ GSW external products. Nostalgia, in contrast, required one external product for each of their 128 functions.
	\item We change the function selection procedure to be able to exploit recently-introduced repacking procedures~\cite{lee_homomorphic_2026}, which are significantly more efficient than the packing key switch used by Nostalgia.
\end{itemize}

\subsection{Setup Level}\label{sec:setup}
The main downside of GSW-based evaluations is the large size of GSW ciphertexts. Overheads stem from two main factors. First, as presented in Definition~\ref{def:mlwe}, these ciphertexts already naturally present an expansion factor $\fhe{\ell}\fhe{r}$ times greater than the ones of MLWE ciphertexts. Second, typical applications requiring GSW ciphertexts often work with bit-decomposed data~\cite{C:AlpPei14}, as they aim at minimizing evaluation noise, which requires messages of norm 1. For our evaluation approach, in particular, we need each bit of the set $S$ (defined in Proposition~\ref{propo:code:reconstruct} and given by the value $m$ in Table~\ref{tab:code_parameters}) to be encrypted in a different GSW ciphertext. As given by Table~\ref{tab:code_parameters}, the cardinality of $S$ can reach hundreds of thousands depending on the code parameters. In practice, we consider $\n \in \{2,8,16\}$, for which $S$ has size at most 11150. Taking parameters from Nostalgia and assuming \emph{seeded LWE}\footnote{The ``a'' component of MLWE ciphertexts (see Definition~\ref{def:mlwe}) is randomly-generated usually through the use of hash functions on random seeds. Therefore, to save storage and communication, it can be replaced with the seed used to generate it. This technique is known as Seeded LWE. See~\cite{JCE:GuiBorAra24} for details.}, encrypting each bit in different GSW ciphertexts would require 46.9MiB, 101.6MiB, and 871.1MiB, for $\n \in \{2,8,16\}$, respectively.

To mitigate this problem, we can pack bits together and reconstruct the  GSW ciphertexts in a setup phase. In more detail, instead of encrypting one bit per GSW ciphertext, we encrypt $\fhe{N}$ bits per GSW ciphertext and use variants of \textsc{MLWE.Repack} to extract each individual bit. This process has been broadly adopted in the FHE literature~\cite{guimaraes_homomorphic_2022,kim_lfhe_2023}. Taking $\fhe{N} = 512$, it would allow the 11150 bits to be encrypted in just $\lceil 11150/512 \rceil = 22$ GSW ciphertexts, and state-of-the-art \textsc{MLWE.Repack} techniques \cite{lee_homomorphic_2026} require only up to $\log_2({\fhe{N}}) = 9$ ciphertext multiplications to extract each bit.
A downside to this is that adding a new level of computation requires one to increase the size of the ciphertext modulus to support the additional noise of the new level. Further, it produces ciphertexts that are not fresh, requiring larger parameters and, hence, affecting performance of the next computation levels. Considering these aspects, we present the setup phase as optional, as it represents a trade-off between key size and transciphering time performance.

\subsection{LFSR Step}\label{subsec:lfsrStep}
The main novelty in our evaluation of the LFSR step is in the use of codes to significantly reduce the number of ciphertext multiplications required to compute LFSR updates. This process was already thoroughly discussed in Section~\ref{sec:problemSt}. Thus, in this section, we only present our concrete instantiation, given by Algorithm~\ref{alg:he:lfsr}. The subprocedure \textsc{CODE.Reconstruct} follows from Proposition~\ref{propo:code:reconstruct}, and is detailed below.
In practice, we only consider relatively small parity-check matrices (up to $\n = 16$, with matrices of at most $446$ columns), which allows us to precompute all combinations of columns and implement \textsc{CODE.Reconstruct} as a lookup table of size $2^{\n}$. For the largest $\n = 16$ considered in the implementation, this lookup table takes just 256KB of storage. In the algorithm, the 400-bit string $k$ represents the linear recurrence vector that produces the $j$-th LFSR bit from the \emph{initial} LFSR state. The process for computing $k$ is similar to that used in Nostalgia and adds negligibly to the overall evaluation costs.

\begin{algorithm}[ht]
\caption{Homomorphic evaluation of the LFSR step}\label{alg:he:lfsr}
\begin{algorithmic}[1]
\Require A list $C_i \in \gsw_{\xi_1}(S_i)$ encrypting all the elements of the set $S$, given by the code with parity-check matrix $H$.
\Require A list $\tilde{C}_i \in \gsw_{\xi_2}(\tilde{K}_i)$ for $i \in [0, N)$ encrypting the current state of the LFSR
\Require A $N$-bit string $k$ representing the feedback polynomial $p'$ for round $j$.
\Ensure A list $\hat{C}_i \in \gsw_{\xi_2}(\tilde{K}'_i)$ for $i \in [0, N)$ encrypting the new state of the LFSR
\For{$i=0$ to $N - 2$}  \Comment{Rotate LFSR}
	\State $\hat{C}_i \gets \tilde{C}_{i+1}$
\EndFor
\State $W \leftarrow \textsc{CODE.Reconstruct}(k, H)$
\State $c \leftarrow \gsw_{\xi_2}(0)$ \Comment{Compute new bit}
\For{$i \in W$}
	\State $c \gets \left(\gsw_{\xi_2}(1) - 2 \cdot c\right) \boxdot C_i + c$ \Comment{Emulate XOR}
\EndFor
\State $\hat{C}_{N-1} \gets c$ \\
\Return $\hat{C}$
\end{algorithmic}
\end{algorithm}

\subsubsection{Details on \textsc{CODE.Reconstruct}.}

Consider a chunk size $\n$, such that $\n|N$, and an $[\ell, \n; 2]$ binary code with parity-check matrix $H \in \F_2^{\n \times \ell}$ and columns $h_0, \dots, h_{\ell - 1}$.
The expanded key $S \in \F_2^{m}$, $m = \ell N / \n$, is defined chunk by chunk from the original key $K \in \F_2^N$: for $c \in [0, N/\n)$ and $i \in [0, \ell)$,
\begin{equation}\label{eq:code:expand}
S_{c \ell + i} = \sum_{u \,:\, (h_i)_u = 1} K_{c \n + u},
\end{equation}
that is, the element $i$ of chunk $c$ of $S$ is the sum (XOR) of the key bits of chunk $c$ selected by column $h_i$ of the parity check matrix. The client computes $S$ in the clear and encrypts it (either directly as GSW ciphertexts, or packed for the optional setup-phase).

Given the N-bit string $k \in \F_2^N$ representing the feedback polynomial $p'$ at some round $j$ (as in Algorithm~\ref{alg:he:lfsr}), \textsc{CODE.Reconstruct} returns a set $W$ of indices such that $\langle k, K \rangle = \sum_{w \in W} S_w$, with $|W| \le 2N/\n$.

\begin{algorithm}[ht]
	\caption{\textsc{CODE.Reconstruct}: expressing a state bit as a short sum of elements of $S$}\label{alg:code:reconstruct}
	\begin{algorithmic}[1]
		\Require A vector $k \in \F_2^N$ (the linear recurrence producing the target bit from the initial state).
		\Require An $[\ell, \n; 2]$ code given by $H = [h_0 | \dots | h_{\ell-1}] \in \F_2^{\n \times \ell}$, $\n \mid N$.
		\Require A table $T : \F_2^{\n} \to ([0, \ell) \cup \{\bot\})^2$ with $T[0] = (\bot, \bot)$, $T[h_i] = (i, \bot)$ and $T[h_i + h_j] = (i, j)$ for $i \ne j$.
		\Ensure $W \subseteq [0, m)$ with $|W| \le 2N/\n$ and $\sum_{w \in W} S_w = \langle k, K \rangle$.
		\State $W \gets \emptyset$
		\For{$c = 0$ to $N/\n - 1$}
		\State $v \gets (k_{c\n}, k_{c\n + 1}, \dots, k_{c\n + \n - 1}) \in \F_2^{\n}$ \Comment{$c$-th chunk of $k$}
		\State $(i, j) \gets T[v]$
		\If{$i \ne \bot$} $W \gets W \cup \{c \ell + i\}$ \EndIf
		\If{$j \ne \bot$} $W \gets W \cup \{c \ell + j\}$ \EndIf
		\EndFor
		\State \Return $W$
	\end{algorithmic}
\end{algorithm}

\paragraph{Correctness.}
Split $k$ into chunks $v^{(c)} \in \F_2^{\n}$ as in line~3, so that $\langle k, K \rangle = \sum_c \sum_u v^{(c)}_u K_{c\n + u}$.
Since the code has covering radius $2$, Lemma~\ref{lem:reduction} guarantees that every $v^{(c)}$ is $0$, a column $h_i$, or a sum $h_i + h_j$ of two columns, so $T$ is well defined on all of $\F_2^{\n}$.
If $v^{(c)} = h_i + h_j$, then by Equation~\eqref{eq:code:expand} $\sum_u v^{(c)}_u K_{c\n + u} = S_{c\ell + i} + S_{c\ell + j}$, and similarly with a single term when $v^{(c)} = h_i$.
Summing over the $N/\n$ chunks gives the claim, with at most two indices per chunk.
The distribution of $|W|$ is given by the counts $\Lambda_k$ of Proposition~\ref{propo:code:reconstruct}; its expectation is the value $k$ reported in Table~\ref{tab:code_parameters}.

\paragraph{The table $T$.}
$T$ depends only on the public code and is built once, offline, by enumerating the $\ell$ columns and the $\binom{\ell}{2}$ pairwise sums and recording, for each of the $2^{\n}$ vectors, one representation (when several exist, any of them may be kept).
Its size is $2^{\n}$ entries of two indices; for the largest chunk we use, $\n = 16$ with $\ell = 446$, this is $256$~KB, and for $\n \in \{2, 8\}$ it is a few bytes.
For codes with more structure the table can be replaced by an on-the-fly decoder; for instance, when $H$ is the amalgamated direct sum of two Hamming matrices sharing the all-one column (Section~\ref{subsec:code}), the index of a column is read from the binary expansion of the corresponding half of $v$.
For the short codes of~\cite{GDT1991,davydov2025newupperboundsbinary} we use the table.

\paragraph{Cost.}
\textsc{CODE.Reconstruct} performs $N/\n$ table lookups and no arithmetic; the vector $k$ itself is maintained in the clear by advancing the linear recurrence (as the update matrix of Nostalgia~\cite{TOSC:CGMMP25}), at a cost of $O(N \cdot \w(p))$ bit operations per keystream bit for a feedback polynomial $p$ of weight $\w(p)$.
Both are negligible next to a single external product, so the whole cost of the LFSR step is the $|W| - 1$ homomorphic XORs of Algorithm~\ref{alg:he:lfsr}.

\subsection{Filter Function}
Finally, the last level of our construction is the Filter Function.
Again, we start by following the same procedure as Nostalgia, and computing every function $f_k$ (one per slice).
Our homomorphic evaluation takes advantage of three important aspects from our Boolean functions family from Definition~\ref{def:our_function}. First, thanks to an improved parameter optimization and the performance advantages enabled by our code-based construction, we are able to work with only $n=99$ variables, a 1.3× improvement over Nostalgia. Second, from the $n+1 = 100$ possible functions, $2(d+1) = 50$ of them map to the constants, which require no homomorphic evaluation. And third, by taking the permutation $P_k$ as the Identity (as justified in Section~\ref{subsec:param}), we are able to compute $f_k$ for $k$ in the interval $n/2 < k < n-d$ as a linear combination between the evaluations in the interval $d < k \leq n/2$ and the original variables, a process which we detail below.

Let's recall the definitions of $q_k$ and $f_k$ and, to simplify the exposition, rename their intervals as $g_k$ and $h_k$:
\begin{align*}
	g_k(x) &= f_k(x) = q_k(x), &\text{ for }& d < k \leq n/2\\
	h_k(x) &= f_k(x) = 1 + q_{n-k}(P_k(x + 1_n)), &\text{ for }& n/2 < k < n-d\\
	q_k(x) &= \sum_{\{i,j\} \in A_{k - d - 1}} x_i x_j & &
\end{align*}

Taking $P_k = I$ and $w = n - k - d - 1$, we have
\begin{align*}
	h_k(x) = 1 + q_{n-k}(x + 1_n) = 1 + \sum_{\{i,j\} \in A_{w}} (x_i + 1)  (x_j + 1)  = \\
	1 + \sum_{\{i,j\} \in A_{w}} (x_i x_j +  x_i + x_j + 1) =
	1 + \sum_{\{i,j\} \in A_{w}} x_i x_j + \sum_{\{i,j\} \in A_{w}} (x_i + x_j + 1) = \\
	1 + q_{n-k}(x) + \sum_{\{i,j\} \in A_{w}} (x_i + x_j) + \sum_{\{i,j\} \in A_{w}} 1
\end{align*}
Notice that $q_{n-k}(x) = g_{n-k}(x)$ and, since $|A_{w}| = r = 31$ is odd, $ \sum_{\{i,j\} \in A_{w}} 1 = 1$, therefore:
$$
h_k(x) = g_{n-k}(x) + \sum_{\{i,j\} \in A_{w}} (x_i + x_j)
$$
where $\sum_{\{i,j\} \in A_{w}} (x_i + x_j)$ can be computed as a simple (and inexpensive) addition of a subset of the input variables. Algorithm~\ref{alg:he:filter} describes our evaluation approach for the Filter Function.

\begin{algorithm}[ht]
\caption{Homomorphic evaluation of the filter function}\label{alg:he:filter}
\begin{algorithmic}[1]
\Require A list $C_i \in \gsw_{\xi_2}(\hat{K}_i)$ for $i \in [0, n)$ encrypting the current filter state, as given by the taps.
\Require A list $\tilde{C}_j \in \gsw_{\xi_2}(s_j)$ for $j \in L$, encrypting the state bits at the linear taps.
\Require A matrix of tuples $A \in \mathbb{Z}^{25 \times 31 \times 2}$, representing the 25 quadratic functions.
\Ensure a ciphertext $c \in \lwe_{\xi_2}(m)$ encrypting the output bit $m \in \mathbb{Z}_2$
\State $F \gets \{0\}$ \Comment{Vector to store the result of each possible function}
\State $w \gets \lfloor n/2 - d \rfloor$
\For{$h=0$ to $w - 1$} \Comment{Computes the first 25 functions}
	\State $F_h \gets \textsc{GSW.InnerProd}(C_i, A_h)$
\EndFor
\For{$h=0$ to $w - 1$}\Comment{Computes the last 25 functions}
	\State $F_{h + w} \gets  F_{w - h - 1} + \textsc{MLWE.Extract}\left(\sum_{\{i,j\} \in A_{w - h - 1}} \left(C_{i} + C_{j}\right)\right)$
\EndFor

\State $p_1 \gets \textsc{MLWE.Repack}([\underbrace{0, \dots, 0}_{\text{$d+1 = 25$ zeros}}, F_0, \dots, F_{2w - 1}, \underbrace{1, \dots, 1}_{\text{$d+1 = 25$ ones}}])$
\State $e \gets \textsc{NextPowerOfTwo}(n)$
\For{$i=0$ to $n - 1$} \Comment{Select the correct result based on HW}
\State $p_1 \gets p_1 \odot \left(C_i \cdot X^{-\fhe{N}/e} + \left(1 - C_i\right)\right)$
\EndFor
\For{$j \in L$} \Comment{Linear taps}
\State $p_1 \gets p_1 + \textsc{MLWE.Extract}(\tilde{C}_j)$
\EndFor \\
\Return $\textsc{LWE.Extract}(p_1)$
\end{algorithmic}
\end{algorithm}

For simplicity, we describe the computation of the last 25 functions (lines 6 and 7 in Algorithm~\ref{alg:he:filter}), based on the linear combination described above, using the naive addition of $2r = 62$ ciphertexts. In practice, for each vector in A, we define an extractor polynomial $p_k = \sum_{\{i,j\} \in A_{k}} (X^{\fhe{N} - i} + X^{\fhe{N} - j})$, which we multiply by the ciphertext $p_0$, created inside \textsc{GSW.InnerProd} (see Algorithm~\ref{alg:he:inner_prod}). This allows use to replace $2r = 62$ ciphertexts additions with a single plaintext times ciphertext multiplication, which is significantly more efficient.

Another improvement of our evaluation method is in the choice of Repacking procedure (line 9) and respective function selection (lines 11 and 12). Nostalgia relies on generic Packing Key Switching~\cite{AC:CGGI16}. We use the recently-proposed Trace-based repacking from~\cite{lee_homomorphic_2026}, which imposes additional structure to the repacked ciphertext (as described in Section~\ref{sec:fhe}), but which also is significantly more efficient than the packing key switch of~\cite{AC:CGGI16} used by Nostalgia.
In more detail, the repacking procedure given by~\cite{lee_homomorphic_2026} over our parameters is defined as $[0, \dots, 0], [\sum_{i=0}^{\fhe{N}}F_{j,i}X^i]_{j\in[0,2w)}, [1, \dots, 1] \mapsto \sum_{i=0}^{e}m_i X^{i\fhe{N}/e}$, where $e$ is the next power of two greater than $n$ and $m = [0, \dots, 0, F_{(0,0)}, \dots, F_{(2w - 1,0)}, 1, \dots, 1]$. In line 12, we adapt to this structure by conditionally multiplying the repacked ciphertext by $X^{-\fhe{N}/e}$, which allows us to ``rotate'' it in multiples of $\fhe{N}/e$ until the correct result is in the constant term, which we extract in line 17.
Finally, the $\ell$ linear taps are XORed into $p_1$ before the extraction (lines 14--16). Since the whole LFSR state is kept encrypted, their state bits are already available as GSW ciphertexts $\tilde{C}_j$, and, as for the linear terms of line 7, each XOR is computed by adding $\textsc{MLWE.Extract}(\tilde{C}_j)$ to $p_1$. The linear taps therefore cost $\ell$ extractions and additions, and no ring multiplication.

\subsection{Cost model}\label{app:cost}
We now give a cost model for the homomorphic evaluation described above,
first as a count of ciphertext operations at each parameter set, then
refined to a count of multiplications in $\ring_{\fhe{q}}$.
We apply it to Simplicity and, for comparison, to
Nostalgia~\cite{TOSC:CGMMP25}.

\paragraph{Operations.}
Per keystream bit, the evaluation performs the following operations; additions, monomial multiplications and extractions are free in this model.
\begin{itemize}
	\item $\mathsf{EP}_1$: external products at level $\xi_1$, with gadget $(\fhe{\ell}_1, \fhe{\beta}_1)$, used to compute the XOR between elements of key. Notice that these products are necessary because we are emulating $\mathbb{F}_2$ arithmetic using GSW on larger parameters.
	\item $\mathsf{KS}_g$: private key switches converting the accumulator into a full GSW ciphertext, $\fhe{r}$ per new state bit, with $\fhe{t}_g$ digits.
	\item $\mathsf{EP}_2$: external products at level $\xi_2$, with gadget $(\fhe{\ell}_2, \fhe{\beta}_2)$.
	\item $\mathsf{KS}_a$: automorphism key switches ($\fhe{t}_p$ digits) of the repacking of~\cite{lee_homomorphic_2026}.
	\item $\mathsf{KS}_p$: packing key switches of~\cite{AC:CGGI16} from LWE to MLWE ($\fhe{t}_p$ digits), used by Nostalgia.
	\item $\mathsf{PT}$: MLWE ciphertext-by-plaintext polynomial multiplications.
\end{itemize}

\paragraph{Counts.}
For Simplicity with parameters $(N, n, d, r)$ and a code with chunk size $\n$, let $k$ be the expected number of elements of $S$ returned by \textsc{CODE.Reconstruct} (Table~\ref{tab:code_parameters}), bounded by $t = 2N/\n$, and let $e = \lceil \log_2 (n + 1) \rceil$. Per keystream bit:
\begin{equation}\label{eq:cost:simplicity}
\begin{aligned}
\mathsf{EP}_1 &= (k - 1)\,\fhe{\ell}_2 \le (t - 1)\,\fhe{\ell}_2 , &
\mathsf{KS}_g &= \fhe{r}, \\
\mathsf{EP}_2 &= \underbrace{\lfloor n/2 \rfloor - d}_{\text{functions}} + \underbrace{n}_{\text{selection}}, &
\mathsf{PT} &= \lfloor n/2 \rfloor - d, \\
\mathsf{KS}_a &= (2^{e} - 1) + (\log_2 \fhe{N} - e). & &
\end{aligned}
\end{equation}
The costs of $\mathsf{KS}_a$ $2^e - 1$ come from the repacking method from~\cite{lee_homomorphic_2026}. The $\ell$ linear taps are free in this model, as they only require ciphertext additions (see Section~\ref{sec:HomomEval}). For Nostalgia~\cite{TOSC:CGMMP25}, the linear recurrence vector has expected weight $N/2$ and every possible function is evaluated by one external product, so
\begin{equation}\label{eq:cost:nostalgia}
\mathsf{EP}_1 = (N/2 - 1)\,\fhe{\ell}_2 \le (N - 1)\,\fhe{\ell}_2, \quad
\mathsf{KS}_g = \fhe{r}, \quad
\mathsf{EP}_2 = n + n, \quad
\mathsf{KS}_p = 1 .
\end{equation}

\paragraph{Concrete instances.}
Table~\ref{tab:cost:comparison} instantiates the model for Nostalgia ($N = 1024$, $n = 128$) and for Simplicity ($N = 400$, $n = 99$, $d = 24$, $\ell = 4$) with $\n \in \{2, 8, 16\}$, at the common parameters $\fhe{N} = 512$, $\fhe{r} = 4$, $(\fhe{\ell}_1, \fhe{\ell}_2) = (4, 1)$ and $\fhe{t}_p = 1$ (Table~\ref{table:HE_params}). For each operation, we provide their cost measured in the number of $\ring_{\fhe{q}}$ multiplications. Costs for \cite{lee_homomorphic_2026} consider optimizations arising from padding, \emph{i.e.}, their repacking works in powers of two, but we only have 99 functions, which allows us to reduce the number of key switchings from 129 to 115.

\begin{table}[ht]
	\centering
	\caption{Cost per keystream bit of the homomorphic evaluation of Nostalgia and Simplicity, in operation counts (Equations~\eqref{eq:cost:simplicity}--\eqref{eq:cost:nostalgia}) and in $\ring_{\fhe{q}}$-multiplications; expected values.}
	\label{tab:cost:comparison}
	\begin{threeparttable}
		\setlength{\tabcolsep}{9pt}
		\begin{tabular}{@{}llrrrr@{}}
			\toprule
			& & & \multicolumn{3}{c}{Simplicity} \\
			\cmidrule(l){4-6}
			Operation & $\ring_{\fhe{q}}$ cost & Nostalgia & $\n = 2$ & $\n = 8$ & $\n = 16$ \\ \midrule
			\multicolumn{6}{@{}l}{\emph{Operation counts}} \\
			$\mathsf{EP}_1$ & $100$                 & $511$ & $149$ & $93.5$ & $48.8$ \\
			$\mathsf{KS}_g$ & $100$ / $75$\tnote{a} & $4$   & $4$   & $4$    & $4$    \\
			$\mathsf{EP}_2$ & $25$                  & $256$ & $124$ & $124$  & $124$  \\
			$\mathsf{KS}_a$ & $20$                  & --    & $115$\tnote{b} & $115$ & $115$ \\
			$\mathsf{KS}_p$ & $10\,240$             & $1$   & --    & --     & --     \\
			$\mathsf{PT}$   & $5$                   & --    & $25$  & $25$   & $25$   \\ \midrule
			\multicolumn{6}{@{}l}{\emph{$\ring_{\fhe{q}}$-multiplications}} \\
			$\mathsf{EP}_1$ & & $51\,100$ & $14\,900$ & $9\,353$  & $4\,883$  \\
			$\mathsf{KS}_g$ & & $400$     & $300$     & $300$     & $300$     \\
			$\mathsf{EP}_2$ & & $6\,400$  & $3\,100$  & $3\,100$  & $3\,100$  \\
			$\mathsf{KS}_a$ & & --        & $2\,300$  & $2\,300$  & $2\,300$  \\
			$\mathsf{KS}_p$ & & $10\,240$ & --        & --        & --        \\
			$\mathsf{PT}$   & & --        & $125$      & $125$      & $125$      \\ \midrule
			Total           & & $68\,140$ & $20\,725$ & $15\,178$ & $10\,708$ \\
			Ratio           & & $1$       & $3.3$     & $4.5$     & $6.4$     \\
			\bottomrule
		\end{tabular}
		\begin{tablenotes}
			\scriptsize
			\item[a] $\fhe{t}_g = 4$ for Nostalgia and $\fhe{t}_g = 3$ for Simplicity.
			\item[b] $129$ automorphisms in general (Equation~\eqref{eq:cost:simplicity}), $115 = (127 - 14) + 2$ after skipping the subtrees whose leaves are all constants.
		\end{tablenotes}
	\end{threeparttable}
\end{table}

In total, the model predicts $3.3$, $4.5$, and $6.4$ times fewer ring
multiplications for $\n=2,8,16$, respectively, and attributes $48\%$
of the cost of the $\n=16$ configuration to the LFSR step.
Both figures
are consistent with the measured timings and profile of
Section~\ref{subsec:practical}. Further improvements arise from aspects
that are not captured by this model, such as the memory profile and
implementation optimizations.

\subsection{Practical implementation}\label{subsec:practical}

\subsubsection{Parameters} We select parameters aiming at 128-bit security level and negligible probability of failure. In particular, parameters $\xi_1, \xi_2$ are similar to Nostalgia, but with a higher Hamming weight, to account for recent attacks on sparse MLWE~\cite{mlwe_attack}. Parameters $\xi'_0, \xi'_1, \xi'_2$ are designed for our 3-level evaluation. Table~\ref{table:HE_params} describes our parameter sets, where $\hat{h}$ is the Hamming weight of the ternary HE secret key.

\begin{table}[ht]
	\centering
	\caption{HE parameters.}
	\label{table:HE_params}
  \begin{threeparttable}
\begin{tabular}{@{\hskip 7.5pt}c@{\hskip 7.5pt}|@{\hskip 7.5pt}c@{\hskip 15pt}c@{\hskip 15pt}c@{\hskip 15pt}c@{\hskip 15pt}c@{\hskip 15pt}c@{\hskip 15pt}c@{\hskip 7.5pt}}
\toprule
Parameter Set & $\hat{N}$ & $\hat{r}$ &  $\hat{h}$ & $\hat{q}$ & $\hat{\sigma}$ & $\hat{\ell}$ & $\hat{\beta}$ \\ \midrule
$\xi_1$   & 512       & 4         & 192       & $2^{64}$ &   $2^{17}$             & 4            & $2^{9}$       \\
$\xi_2$   & 512       & 4         & 192       & $2^{64}$ & $2^{17}$             & 1            & $2^{13}$      \\
${\xi'_0}^{\mathsf{*}}$   & 512       & 7         & $1024$       & $\sim 2^{89}$ &   $3.2$             & 4            & $\sim  2^{17}$       \\
$\xi'_1$   & 512       & 5         & 192       & $2^{64}$ &   $2^{5}$             & 4            & $2^{9}$       \\
$\xi'_2$   & 512       & 5         & 192       & $2^{64}$ & $2^{5}$             & 1            & $2^{13}$      \\
\bottomrule
\end{tabular}
\begin{tablenotes}
    \scriptsize
    \item $^{\mathsf{*}}$ RNS parameter set. The ciphertext modulus is composed of 4 primes between $2^{16}$ and $2^{17}$ bits each. Key switching keys extend the RNS basis with a 22-bit prime.
  \end{tablenotes}
  \end{threeparttable}
\end{table}

\subsubsection{Main Results}

We implement the homomorphic evaluation of our cipher using the MOSFHET library~\cite{JCE:GuiBorAra24} and benchmarked it on an
\texttt{r8i.metal-48xl} instance on AWS (Intel(R) Xeon(R) 6975P-C at 3.9GHz). All other results are measured on the same machine. For Margrethe, we also report their multithreaded execution on 14 threads, denoted (14T). For Nostalgia, we note that the authors have not reported the size of evaluation keys, but only for the encryption of the symmetric key. All other key sizes include all required public keys. Section~\ref{app:cost} presents a cost model of LFSR-based HHE, which further explains the results presented in this section.

\begin{table}[ht]
	\centering
	\caption{Comparison with other transciphering solutions using TFHE. Multithreaded executions with $n$ threads are denoted by $n$T}
	\label{tab:hefriendly}
\begin{tabular}{@{\hskip 10pt}l@{\hskip 5pt}r@{\hskip 7.5pt}|@{\hskip 7.5pt}r@{\hskip 15pt}r@{\hskip 15pt}r@{\hskip 10pt}}
\toprule
Cipher        & $\n$  & Key size & Latency (ms) & Throughput (bits/s) \\ \midrule
Margrethe~\cite{Indo:HofMeaSta23,TCHES:GHM25} (14T) & & 64 MiB & 2.3          & 1723.8              \\
Margrethe~\cite{Indo:HofMeaSta23,TCHES:GHM25}    &    & 64 MiB & 19.9         & 200.4               \\
Nostalgia~\cite{TOSC:CGMMP25}  &    & 80 MiB & 34.8         & 28.7                \\
Transistor~\cite{C:BBB+25} &  & 13.5 MiB  & 183.8        &      92.5           \\ \hline
\textbf{Simplicity} & $2$ &  47.3 MiB  & 8.9        & 112.4                \\
\textbf{Simplicity} (2T) & $2$ &  47.3 MiB  & 5.9        & 168.8                \\
\textbf{Simplicity} & $8$ &  101.9 MiB  & 6.7        & 149.5                \\
\textbf{Simplicity} (2T) & $8$ &  101.9 MiB  & 4.0        & 252.3                \\
\textbf{Simplicity} & $16$ &  871.5 MiB  & 4.8        & 208.9                \\
\textbf{Simplicity}  (2T) & $16$ &  871.5 MiB  & 2.6        & 377.8                \\
\bottomrule
\end{tabular}
\end{table}

\subsubsection{Setup Phase} While our most competitive results require somewhat large keys, one can compress them significantly with our optional setup phase. The MOSFHET library only supports moduli up to 64 bits, which is not enough for the parameter set $\xi'_0$, required to implement the extract procedure described in Section~\ref{sec:setup}. Therefore, we implemented the setup procedure using an RNS-based HE scheme that receives packed keys on parameter $\xi'_0$, and produces MOSFHET-compatible GSW encryptions at parameter $\xi'_1$. Table~\ref{tab:setup_phase} presents our results. We note that results are on average $1.4\times$ higher than in Table~\ref{tab:hefriendly}, since we have to use $\fhe r = 5$ instead of $4$ to accommodate the additional noise from key expansion. The failure probability remains negligible in all cases and key size includes all required keys.

\begin{table}[ht]
	\centering
	\caption{Results including setup phase. Multithreaded executions with $n$ threads are denoted by $n$T. The setup-phase considers 1 and 8 threads in all cases.}
	\label{tab:setup_phase}
\begin{tabular}{@{\hskip 10pt}l@{\hskip 5pt}r@{\hskip 7.5pt}|@{\hskip 7.5pt}r@{\hskip 15pt}r@{\hskip 15pt}r@{\hskip 15pt}r@{\hskip 15pt}r@{\hskip 15pt}r@{\hskip 15pt}}
\toprule
Cipher        & $\n$ & Key size & \multicolumn{2}{c}{Setup (s)} & Latency  & Throughput\\
        &  &  & 1T & 8T &  (ms) & (bits/s) \\ \midrule
\textbf{Simplicity} & $2$ & 3.5 MiB  & 20.9 & 18.2 & 12.4        & 80.5                \\
\textbf{Simplicity} (2T) & $2$ & 3.5 MiB & 20.9 & 18.2  & 8.3        & 120.6                \\
\textbf{Simplicity} & $8$ & 3.5 MiB  & 45.1 & 19.1 & 9.2        & 108.2                \\
\textbf{Simplicity} (2T) & $8$ & 3.5 MiB & 45.1 & 19.1 & 5.5        & 182.1                \\
\textbf{Simplicity} & $16$ & 3.8 MiB & 386.9 & 59.6 & 6.5        & 153.8                \\
\textbf{Simplicity}  (2T) & $16$ & 3.8 MiB & 386.9 & 59.6 & 3.6        & 280.2                \\
\bottomrule
\end{tabular}
\end{table}

\begin{remark}[Multithreading]
Our multithreaded execution parallelizes Simplicity based on a pipeline design that executes LFSR step (Algorithm~\ref{alg:he:lfsr}) and the filter function (Algorithm~\ref{alg:he:filter}) at the same time. This enables an improvement not only in throughput but also in \emph{first-bit} latency based on the observation that the first bit is produced directly from the initial state. Specifically, the LFSR step can process the next bit at the same time that the filter function processes the first, yielding a real latency improvement (and not only a throughput one, typical in pipeline designs). We note this technique can be extended to improve latency for any number of bits (\emph{i.e.}, one may produce $k$ LFSR bits in parallel, synchronize the threads, and proceed with $k$ filter evaluations, also in parallel). In particular, using 128 threads, we produce 128 bits in just 17.7ms, which results in more than 7k bits per second. We note these are all optimizations aiming at latency. For throughput, one could advance the LFSR state arbitrarily, and generate multiple parts of the bit stream independently without any synchronization, which would likely yield significantly higher throughput.
\end{remark}

\section{Conclusion}

In this work, we introduced Simplicity, a new filtered-LFSR-based stream
cipher designed for hybrid homomorphic encryption. On the symmetric side,
we introduced a new subclass of weightwise quadratic Boolean functions that
is constant on the extremal Hamming-weight slices and quadratic on the
intermediate ones. We established several cryptographic properties of this
class, including balancedness and bounds on its algebraic immunity and
nonlinearity. These results allow us to select a filtering function with
provable guarantees against the main attacks on filtered LFSRs, leading to
the concrete parameters $(N,n,d,r)=(400,99,24,31)$, with four linear taps, for our main 128-bit
security instance.

Independently of the choice of filtering function, we introduced a
coding-theoretic technique for reducing the cost of homomorphically
evaluating an LFSR. The technique stores encryptions of suitable linear
combinations of the initial state and uses covering codes to reconstruct
subsequent state bits from a small number of these ciphertexts. Different
codes provide a trade-off between server-side storage and the number of
fresh ciphertexts required for reconstruction. This approach reduces both
the number of costly homomorphic operations and the associated error growth,
and can in principle be applied to other LFSR-based HHE constructions.

We combined these ingredients with an adapted homomorphic evaluation. The
structure of the filtering function allows all its possible slice
restrictions to be evaluated efficiently, while the code-based reconstruction
reduces the cost of advancing the LFSR. Our cost model illustrates the
respective contributions of these techniques and predicts up to a $6.8$
factor reduction in ring multiplications compared with Nostalgia for the
considered configurations. We also proposed an optional setup phase that
substantially reduces the evaluation-key size when such a preprocessing
phase is acceptable.

Our implementation confirms that these improvements translate into low
transciphering latency. For the main parameter set, the different code
configurations expose a storage--latency trade-off, with the fastest
single-threaded configuration reaching a latency of $4.8$~ms per bit and a
throughput of $208.9$ bits/s. Using two threads further reduces the latency
to $2.6$~ms per bit, with a throughput of $377.8$ bits/s. Simplicity also
retains a high degree of parallelism: using $128$ threads, our implementation
produces $128$ bits in $17.7$~ms, corresponding to a throughput above
$7\,000$ bits/s. This parallelization remains latency-oriented; a
throughput-oriented implementation could evaluate independent portions of
the keystream without synchronization and potentially achieve still higher
throughput. At the single-thread level, Simplicity improves the latency over
Nostalgia by a factor of $7.3$ and over Transistor by a factor of $38.4$.

\medskip

Several directions remain open. First, it would be interesting to investigate
$p$-ary filtered LFSRs in the HHE setting. Moving beyond binary LFSRs and
filtering functions may lead to different trade-offs with FHE schemes
supporting larger plaintext spaces, while requiring the corresponding
cryptographic criteria and attacks to be reconsidered. Second, the
coding-theoretic reconstruction technique could be generalized by starting
from codes of covering radius larger than two. Understanding the resulting
trade-off between code length, covering radius, storage, and homomorphic
reconstruction cost may lead to further improvements. A related practical
question is whether \textsc{CODE.Reconstruct} can be implemented efficiently
without a precomputed syndrome lookup table. Such an approach could make
larger chunk sizes practical without the corresponding growth in memory.

Finally, the filter function construction considered here is only one
possible way of combining strong cryptographic properties with efficient
homomorphic evaluation. Other families of Boolean functions deserve to be
investigated in this setting, including the functions introduced by
Méaux and Seuré~\cite{eprint:MeaSeu26} and the Maiorana--McFarland subclass considered
by Carlet and Sarkar~\cite{eprint:CarSar25}. It would be interesting to
assess the trade-offs offered by these families in HHE-oriented filtered
LFSRs, as well as to exhibit new filter functions combining resistance to
classical attacks with efficient homomorphic evaluation.

\section*{Acknowledgments}

Pierrick Méaux was funded by the European Research Council (\textsf{ERC}) under the Advanced Grant program (reference number: 787390). Antonio Guimarães was supported by Grants JDC2024-055789-I and CEX2024-001471-M funded by MICIU/AEI/10.13039/501100011033 and ESF+; and by the ERC Proof of Concept grant VERIFHE (GA: 101287502). Funded by the European Union. Views and opinions expressed are however those of the author(s) only and do not necessarily reflect those of the European Union or the European Research Council. Neither the European Union nor the granting authority can be held responsible for them.

\bibliographystyle{alpha}
\bibliography{add}

\end{document}